\documentclass[aps, prb, onecolumn, nofootinbib, citeautoscript, 10pt]{revtex4-2}

\usepackage[papersize={8.5in,11in}]{geometry}

\usepackage[colorlinks=true]{hyperref}
\hypersetup{
	bookmarks=true,         
	unicode=false,          
	pdftoolbar=true,        
	pdfmenubar=true,        
	pdffitwindow=false,     
	pdfstartview={FitH},    
	pdfkeywords={keyword1} {key2} {key3}, 
	pdfnewwindow=true,      
	colorlinks=true,       
	linkcolor=blue,           
	citecolor=blue,        
	filecolor=magenta,      
	urlcolor=blue           
} 

\usepackage{amsmath,amssymb, ulem, float} 
\usepackage{comment, cancel}
\usepackage[version=4]{mhchem}
\usepackage{dcolumn}
\usepackage[tight]{subfigure} 
\usepackage[dvipsnames]{xcolor} 
\usepackage{color, enumitem}
\usepackage{amssymb,amsmath}
\usepackage{tabularx, graphicx}
\usepackage{bbm,bm,array,physics}
\usepackage{dsfont, makecell}

\def \nn{\nonumber \\}

\DeclareMathOperator{\sgn}{sgn}
\newcommand{\Eo}{E_{\rm o}}

\begin{document}

\title{Exceptional-point criticality beyond the central charge: Logarithmic, Galilean, and Schr\"odinger field theories}

\author{Ipsita Mandal}
\email{ipsita.mandal@snu.edu.in}

\affiliation{Department of Physics, Shiv Nadar Institution of Eminence (SNIoE), Gautam Buddha Nagar, Uttar Pradesh 201314, India}

\begin{abstract}
We study free-fermion chains with an exceptional point (EP) at a gap closing and ask which field-theoretic structures describe their critical behaviour. The fractional-power dispersion is the single-band remnant of a local multiband model with a Jordan block, which makes the results exact for the free theory. Since a single central charge does not fix them, the symmetry, the scaling dimensions, the correlators, the entanglement entropy, and the finite-size spectrum are determined separately. The dynamical exponent is set by the Puiseux exponent, while the Jordan structure determines whether logarithmic correlators arise. The linear dispersion gives a relativistic-like logarithmic theory, which in the simplest case is a symplectic-fermion theory with a complex velocity. Its two Virasoro algebras contract to the sector of the Galilean conformal algebra with vanishing rapidity. The square-root dispersion has the Schr\"odinger symmetry with the position playing the role of time, whereas higher Puiseux orders have scale invariance as their only manifest symmetry, and neither class has a Virasoro algebra. The entanglement entropy depends on the regularisation of the unbounded correlation matrix, and its logarithmic coefficient is fixed by the principal angles between the filled subspaces on the two sides of the EP. The Casimir energy of a ring yields a universal complex amplitude in place of a central charge. The nonlocality and the one-sidedness of the correlations stem from the non-analytic dispersion, whereas the Jordan structure determines the logarithms and the staircase of dimensions.
\end{abstract}

\maketitle

\tableofcontents

\section{Introduction}
\label{secintro}

Exceptional points (EPs) are the branch points of the spectra of non-Hermitian (NH) Hamiltonians, at which eigenvalues and eigenvectors coalesce \cite{BerryDeg, Heiss, ips-emil}. Their properties and applications have been reviewed extensively \cite{emil_review,Ding2022,EPreview,ozdemir2019parity}, and the emergence and coalescence of multiple EPs have been studied in detail \cite{PhysRevX.6.021007}. The topological classification of NH bandstructures \cite{Shen2018,Kawabata2019,okuma2023}, the symmetry-protected nodal phases and multifold EPs \cite{emil_nh_nodal,prl_eps}, and the sensing applications of EPs \cite{emil-budich} form the broader background. EPs are stable under various symmetries, and the symmetry class constrains both their order and the strength of the singularity \cite{ips-emil,ips-kang,ips-puiseux}. They also characterise the topological phase transitions of chiral Majorana fermions and topological superconductors \cite{ips-ep-epl,ips-tewari}. In lattice models, the associated gap-closings are detected by the biorthogonal polarisation \cite{ips-bp}, and EPs appear in NH generalisations of exactly solvable models and of topological-pumping set-ups \cite{ips-yao-lee,ips-NH-pumping}.

Around an EP of order $n$ (EP$_n$), the eigenvalues split as a fractional power of the deviation from the defective point, as dictated by the Puiseux expansion \cite{ips-puiseux}. When such a point is the transition point of a one-dimensional (1d) NH chain, the low-energy theory can be a non-unitary conformal field theory (CFT) in $(1+1)$ spacetime dimensions, abbreviated as $(1+1)$d. We consider gap-closing critical points of 1d free-fermion NH chains, at which the closing occurs through an EP$_n$. The filled branch near such a point has the dispersion $E\sim k^{1/n}$ or, in the resonant case, a linear one. Two lattice realisations anchor the discussion. The critical NH Su--Schrieffer--Heeger (SSH) chain of Ref.~\cite{prb107} has a linear dispersion at $k=\pi$, whereas the two-band chain of Ref.~\cite{yi-2023} has a linear or a square-root dispersion at the same momentum, depending on its parameters. The linear case, with a dispersion proportional to $k$, is described by the $b\,c$-ghost CFT with central charge $c=-2$ \cite{chang,prb107,io-2026}. For branch points of the square-root type, numerical studies of the entanglement have been interpreted in terms of complex CFTs \cite{yi-2023}. Here, we ask whether, and in what sense, the critical point of an NH chain at an EP$_n$ with a dispersion proportional to $k^{1/n}$ is described by a CFT, and we identify the theory whenever it exists.

Although a dispersion proportional to $k^{1/n}$ appears to require a nonlocal Hamiltonian, this is not the case. In a Hermitian free-fermion chain with finite-range hopping, the Bloch Hamiltonian is a Hermitian matrix whose entries are analytic functions of the momentum $k$. Its eigenvalues can then be chosen as analytic functions of real $k$ \cite{kato}, and the expansion around a gapless point along each branch contains only whole-number powers of $k$. For instance, the matrix $\begin{pmatrix}0&b(k)\\b^*(k)&0\end{pmatrix}$ with an analytic function $b(k)$ has $E^2=|b(k)|^2$. This is non-negative, and its zeros therefore have even order. It cannot behave as $E^2\propto k$, which changes sign at $k=0$. A fractional power thus cannot arise in this setting. It does arise for a long-range power-law hopping, as in the lattice models of Ref.~\cite{laskin-zaslavsky}. NH matrices behave differently. At a fixed $k$, the energies are the roots of the characteristic polynomial of the single-particle Hamiltonian, and a root of a smooth polynomial equation need not be smooth. The simplest example is $H(k)=\begin{pmatrix}0&1\\k&0\end{pmatrix}$, whose entries are polynomials in $k$ and whose characteristic equation is $E^2=k$. The eigenvalues $E=\pm\sqrt{k}$ are real for $k>0$ and imaginary for $k<0$, and the eigenvectors $(1,\pm\sqrt{k})^T$ become parallel as $k\to 0$. At $k=0$, the matrix is $\begin{pmatrix}0&1\\0&0\end{pmatrix}$, which has the single eigenvalue $0$ and the single eigenvector $(1,0)^T$, and it is therefore defective. If the lower-left entry is $k^2$, the same defective matrix at $k=0$ gives the linear dispersion $E=\pm k$. The $3\times 3$ matrix with ones on the first superdiagonal and $k$ in the lower-left corner gives $E^3=k$. These cases differ only by the power of $k$ in the entry that closes the Jordan chain. The non-smooth behaviour thus comes from solving for the energies near a defective point, and not from any long-range hopping. This is the situation for one of the two classes of EPs in the NH free-fermion models of Ref.~\cite{yi-2023}, where the dispersion is proportional to $\sqrt{k}$. The other class has a dispersion proportional to $k$ together with a defective Hamiltonian at the EP, and it is also realised in the free-fermion field theory of Ref.~\cite{io-2026}.

At a gap closing (i.e., at a critical point), the long-distance physics is expected to be independent of the lattice details, and a CFT organises this content. The scaling dimensions fix the power-law decay of the correlation functions, and the dynamical exponent fixes how the energy scales with the momentum. In a relativistic CFT, the central charge fixes the logarithmic growth of the entanglement entropy of a segment and the $1/L$ term in the ground-state energy of a ring. These are the quantities accessed by numerics on NH chains, which find $c=-2$ or $c=1$ depending on the boundary conditions \cite{prb107,yi-2023}, and a CFT framework is needed to interpret such values. Non-unitarity adds further physical content. The logarithmic partners record the Jordan block of the Hamiltonian at the EP, and their presence distinguishes a defective critical point from a diagonalisable one. The scaling dimensions also determine which interactions are relevant, and they therefore control the stability of the EP critical point.

A CFT description consists of four pieces of data. The first is a symmetry algebra, which fixes the form of the correlation functions of the primary fields. The second is the spectrum of scaling dimensions of these fields. The third is a central charge, which is probed by the finite-size spectrum and by the entanglement entropy. The fourth is specific to non-unitary theories, and it concerns the logarithmic partners, which appear when the dilatation operator cannot be diagonalised. In a unitary relativistic CFT, the Virasoro algebra ties these pieces together, and a single number $c$ suffices. At an EP, they have to be determined separately. The dispersion $E\sim k^{1/n}$ does not belong to a relativistic theory for $n\geq 2$, and the Hamiltonian is not diagonalisable at the critical momentum.

An EP$_n$ is a statement about an $n$-band matrix, and the fractional power arises only on eliminating $n-1$ components. We therefore start from the local $n$-band model of Sec.~\ref{secmodel}, for which all four pieces of data can be obtained exactly in the free theory. The symmetries are read off from the local action, and the scaling dimensions follow from the requirement that every term of the action is marginal. The central charge is probed by the entanglement entropy of a segment and by the finite-size spectrum. The logarithmic partners are detected through logarithms in the correlators, and their origin is traced to the Jordan block of the single-particle Hamiltonian. For a quadratic Hamiltonian, Wick's theorem ensures that nothing else is needed. Non-unitarity enters in two ways. The Hamiltonian is not Hermitian, and its spectrum is therefore complex with non-orthogonal eigenvectors. In addition, the ground state is the biorthogonal state obtained by filling all single-particle states with $\Re E<0$, and expectation values are evaluated between the left and right many-body states~\cite{prb107,yi-2023}. The correlation matrix is then an NH projector, and the eigenvalues of its restriction to a segment need not lie in the interval $[0,1]$.

Four families of EPs organise the discussion, as listed in Table~\ref{tabcases}. They are distinguished by the order $n$ and by the exponent $\nu/n$ of the Puiseux series, where $\nu$ is the degree of the corner entry of Eq.~\eqref{eqham}. The linear case $n=\nu=2$ is the one for which a CFT identification is known, namely the symplectic-fermion (SF) theory with $c=-2$ \cite{chang,prb107}. We show that the single-component form of the local model is exactly the SF action with a complex velocity, and that the logarithms in the correlators have the Jordan structure of a logarithmic CFT. The linear case with $n=\nu\geq 3$ generalises this structure to $n$ chiral movers with complex velocities. For $n=2$, the two chiral Virasoro algebras admit a contraction to the sector of the Galilean conformal algebra (GCA) \cite{bagchi-gopakumar, ips-gca-rep, ips-gca, ips-gca-susy, ips-rayyan} with vanishing rapidity, and the Jordan block then provides a nilpotent Hamiltonian for it. The full GCA is not realised. The square-root case $n=2$, $\nu=1$ has no relativistic invariance. Its free theory has the Schr\"odinger symmetry with the position $x$ playing the role of time, and the natural CFT is nonrelativistic (NR) in the sense of Ref.~\cite{son-nishida}. Such a theory has no Virasoro algebra and no central charge, and the entanglement entropy and the Casimir energy of a ring are the quantities that can be compared with a CFT. For $n\geq 3$ and $\nu=1$, scale invariance is the only manifest symmetry, and the entropy is again the main diagnostic.

\begin{table}[t!]
\centering
\small
\renewcommand{\arraystretch}{1.5}
\begin{tabular}{|c|c|c|c|c|c|}
\hline
Case $(n,\nu)$ & Dispersion & $\varkappa$ & \makecell{Symmetry of the\\ free theory} & Logarithms & CFT identification \\
\hline
$(2,2)$ & $E\sim k$ & $1$ & \makecell{Relativistic with\\ complex velocity} & Yes (resonant) & SF theory, $c=-2$ \\
\hline
$(2,1)$ & $E\sim k^{1/2}$ & $1/2$ & \makecell{Schr\"odinger group,\\ $x$ as time} & No & \makecell{Free NR field,\\ no Virasoro algebra} \\
\hline
$(n,1)$, $n\geq 3$ & $E\sim k^{1/n}$ & $1/n$ & \makecell{Scale and\\ translation invariance} & No & Not identified \\
\hline
$(n,n)$, $n\geq 3$ & $E\sim k$ & $1$ & \makecell{$n$ chiral movers with\\ complex velocities} & 
\makecell{Yes (resonant),\\ one power of $\ln$} & 
\makecell{$n_\pm$ chiral complex fermions,\\$c_R-c_L=n_+-n_-$} \\
\hline
\end{tabular}
\caption{\label{tabcases} Local model of Eq.~\eqref{eqham}: families of EP$_n$, labelled by the order $n$ and the degree $\nu$. Here $\varkappa$ is the dynamical exponent, $n_\pm$ are the numbers of right-moving and left-moving chiral fermions, and $c_R$ and $c_L$ are the corresponding chiral central charges.}
\end{table}

The results are exact for the free theory, and interactions are discussed only through tree-level power counting. Section~\ref{secmodel} introduces the local model, the staircase of dimensions, the tree-level classification of interactions, and the biorthogonal ground state. The resonant case is treated in Sec.~\ref{secres}, and the contraction of its two Virasoro algebras to a sector of the GCA is derived in Sec.~\ref{secgca}. The Puiseux case follows in Sec.~\ref{secpui}, together with the operator content of the corresponding free theories and the symmetry-restricted three-band chains of Ref.~\cite{ips-puiseux}. The entanglement entropy and the finite-size spectrum, which probe the central charge, are treated in Sec.~\ref{secprobes}. In Sec.~\ref{seclr}, we compare with the fractional long-range lattice models of Ref.~\cite{laskin-zaslavsky}, and Sec.~\ref{secsum} contains the discussion. The intermediate steps of the derivations and the numerical details are given in the Appendices.

\section{Local $n$-band model with a Puiseux dispersion}
\label{secmodel}

A band with $E\sim k^{1/n}$ cannot be written as a polynomial in $k$, but it is a characteristic root of a polynomial matrix. The simplest local $n$-band matrix with this property places all the structure of the EP in a Jordan block and in the single entry that closes the chain. The corresponding field theory has $n$ components, is first order in time, and has a nilpotent mass term. Let $J_n=\sum_{a=1}^{n-1}\lvert a\rangle\langle a+1\rvert$ denote the nilpotent Jordan block, and consider the Bloch Hamiltonian
\begin{align}
\label{eqham}
H_n(k) = J_n + u\,k^{\nu}\,\lvert n\rangle\langle 1\rvert \,,
\end{align}
where $u=e^{i\phi}$ is a fixed phase, $\nu$ is a positive integer, and $k$ is the 1d momentum along the chain. All systems considered here are 1d, and $k$ is a scalar throughout. We set $\nu=1$ unless stated otherwise. The characteristic polynomial is $\det\left(E-H_n\right)=E^n-u\,k^{\nu}$, and the eigenvalues are
\begin{align}
\label{eqeig}
E_s(k) = \varsigma^{s}\,\mathcal E(k)\,, \quad \varsigma = e^{2\pi i/n}\,, \quad \mathcal E(k)=\left(u\,k^{\nu}\right)^{1/n}\,,
\end{align}
with $s=0,\dots,n-1$. The point $k=0$ is an EP$_n$, since $H_n(0)=J_n$ is defective. For $n=2$ and $n=3$, the matrix reads
\begin{align}
\label{eqH23}
H_2(k)=\begin{pmatrix} 0 & 1 \\ u\,k^{\nu} & 0 \end{pmatrix}, \quad
H_3(k)=\begin{pmatrix} 0 & 1 & 0 \\ 0 & 0 & 1 \\ u\,k^{\nu} & 0 & 0 \end{pmatrix}.
\end{align}
The many-body Hamiltonian is $\hat H=\sum_k\Psi_k^\dagger\,H_n(k)\,\Psi_k$, where $\Psi_k$ is the $n$-component fermionic operator. In real space,
\begin{align}
\label{eqHreal}
\hat H=\int dx\;\Psi^\dagger(x)\left[J_n+u\left(-i\,\partial_x\right)^{\nu}\lvert n\rangle\langle 1\rvert\right]\Psi(x)\,,
\end{align}
which is local for every $\nu$, since the corner entry contains $\nu$ spatial derivatives.

The right and left eigenvectors follow from $(H_n\,r)_a=r_{a+1}$ for $a<n$ and $(H_n\,r)_n=u\,k^{\nu}\,r_1$ as
\begin{align}
\label{eqvec}
r_s = \left(1, E_s, \dots, E_s^{n-1}\right)^T, \quad
l_s = \left(E_s^{n-1}, \dots, E_s, 1\right), \quad
l_s\,r_s = n\,E_s^{n-1}\,.
\end{align}
The biorthogonal projectors $P_s=r_s\,l_s/(l_s\,r_s)$ have the simple elements
\begin{align}
\label{eqproj}
\left(P_s\right)_{ab} = \frac{E_s^{a-b}}{n}\,, \quad \sum_{s=0}^{n-1}P_s=\mathbb{I}\,,
\end{align}
where the completeness relation follows from $\sum_s \varsigma^{s\,m}=n\,\delta_{m\,0}$ for $|m|<n$. For a non-Hermitian Hamiltonian, the left eigenvector $l_s$ and the right eigenvector $r_s$ of a band are not related by Hermitian conjugation. Their overlap $l_s\,r_s$ is therefore not fixed by the norms of the two vectors. The Petermann factor quantifies this mismatch as the ratio of the product of the squared norms, $\left(l_s\,l_s^\dagger\right)\left(r_s^\dagger\,r_s\right)$, to $\left|l_s\,r_s\right|^2$, which is independent of the normalisation of each vector. The Cauchy--Schwarz inequality implies that this ratio is at least unity, with equality only if $l_s$ is proportional to $r_s^\dagger$, as is the case for Hermitian and, more generally, normal matrices. Its inverse is the square of the phase rigidity, which lies between zero and one. The factor has been introduced in laser physics, where it gives the excess-noise enhancement of the spontaneous-emission linewidth in systems with non-orthogonal modes \cite{petermann,siegman,berry-petermann}. At an EP, the left and right eigenvectors become orthogonal, $l_s\,r_s\to 0$, while their norms remain finite. The factor then diverges, and this divergence is the signature of the eigenvector singularity. For the present model, the Petermann factor of the $s^{\rm th}$ band is
\begin{align}
\label{eqpet}
\mathcal K_s = \frac{\left(l_s\,l_s^\dagger\right)\left(r_s^\dagger\,r_s\right)}{\left|l_s\,r_s\right|^2}
= \frac{\left[\mathcal N_n\!\left(|E_s|^2\right)\right]^2}{n^2\,|E_s|^{2(n-1)}}\,, \quad
\mathcal N_n(\xi)=\sum_{a=0}^{n-1}\xi^{a}\,.
\end{align}
It equals unity on the circle $|E_s|=1$, where $H_n$ is unitary, and it diverges at the EP as
\begin{align}
\label{eqpetdiv}
\mathcal K_s \simeq \frac{1}{n^2\,|k|^{2\nu(n-1)/n}} \quad (k\to 0)\,.
\end{align}
The resolvent $\mathsf G(\omega,k)=(\omega-H_n)^{-1}$ has elements that share the denominator $\omega^n-u\,k^{\nu}$,
\begin{align}
\label{eqres}
\mathsf G_{ab}(\omega,k)=\begin{cases}
\dfrac{\omega^{n-1-(b-a)}}{\omega^n-u\,k^{\nu}} & \text{ for } b\geq a \\[3mm]
\dfrac{u\,k^{\nu}\,\omega^{a-b-1}}{\omega^n-u\,k^{\nu}} & \text{ for } a>b
\end{cases}.
\end{align}
To derive Eq.~\eqref{eqres}, we use the spectral decomposition and Eq.~\eqref{eqproj}, which give $\mathsf G_{ab}=\frac1n\sum_s E_s^{a-b}/(\omega-E_s)$. Expanding $1/(\omega-E_s)=\sum_{j\geq 0}E_s^{j}/\omega^{j+1}$ and using $\sum_s E_s^{\iota}=n\,(u\,k^{\nu})^{\iota/n}$ for $\iota$ a multiple of $n$ and zero otherwise, only the terms with $j+a-b\in n\,\mathbb{N}_0$ survive. For $b\geq a$, one obtains the geometric series $\omega^{a-b-1}\sum_{\iota\geq 0}\left(u\,k^{\nu}/\omega^{n}\right)^\iota=\omega^{n-1-(b-a)}/\left(\omega^n-u\,k^{\nu}\right)$, which is the first line of Eq.~\eqref{eqres}. For $a>b$, the sum starts at $\iota=1$, which gives the second line.

The denominator is the local single-component operator. In real space, Eq.~\eqref{eqham} gives $\psi_{a+1}=i\,\partial_t\psi_a$ for $a<n$, and the first component alone obeys
\begin{align}
\label{eqsingle}
\left(i\,\partial_t\right)^{n}\psi_1 = u\left(-i\,\partial_x\right)^{\nu}\psi_1 \,.
\end{align}
The remaining components are its time derivatives. The Hamiltonian is nonlocal only if one insists on writing the dynamics as $i\,\partial_t\psi_1=\left(u\,k^{\nu}\right)^{1/n}\psi_1$. Equation~\eqref{eqsingle} is instead local, of order $n$ in time and of order $\nu$ in space.

\subsection{Scale covariance and the staircase of dimensions}
\label{secscale}

The first piece of CFT data is the symmetry. Translations in $t$ and $x$ are manifest, and the question is whether the action is also invariant under an anisotropic rescaling of the two coordinates. The Jordan chain turns out to fix the answer completely. The action of the multiplet is
\begin{align}
\label{eqact}
S = \int dt\,dx\;\bar\psi_a\left[i\,\partial_t\,\delta_{ab}-\left(H_n\right)_{ab}\!\left(-i\,\partial_x\right)\right]\psi_b\,.
\end{align}
Let $[x]=-1$ and $[t]=-\varkappa$ in units of inverse length, and let $\psi_a$ and $\bar\psi_a$ have dimensions $\Delta_a$ and $\bar\Delta_a$. Each term in Eq.~\eqref{eqact} must have dimension $1+\varkappa$. The diagonal term gives $\Delta_a+\bar\Delta_a=1$, and the Jordan term $\bar\psi_a\,\psi_{a+1}$ gives $\Delta_{a+1}-\Delta_a=\varkappa$. The corner term $\bar\psi_n\,\partial_x^{\nu}\,\psi_1$ closes the chain and requires $\Delta_n-\Delta_1=\nu-\varkappa$. Consistency of the last two conditions fixes
\begin{align}
\label{eqz}
\varkappa=\frac{\nu}{n}\,, \quad \Delta_a=\Delta_1+(a-1)\,\frac{\nu}{n}\,, \quad \bar\Delta_a=1-\Delta_a\,.
\end{align}
The dynamical exponent is thus the exponent of the Puiseux series, and the Jordan block is made marginal by a staircase of dimensions with a uniform step $\varkappa$. The $n^{\rm th}$ step is supplied by the $\nu$ derivatives in the corner term, which is possible for every $n$ only because the theory is multicomponent. The scale invariance of the single-component Eq.~\eqref{eqsingle} is the same statement, since $\psi_a=\left(i\,\partial_t\right)^{a-1}\psi_1$ are descendants with dimensions shifted by $\varkappa$ per time derivative.

The same counting applies to entries below the diagonal. A term $\bar\psi_{a+m}\,\partial_x^{\nu}\,\psi_a$ with $1\leq m\leq n-1$ requires $\Delta_{a+m}-\Delta_a=\nu-\varkappa$, and the uniform step gives $m\,\varkappa=\nu-\varkappa$, namely $\varkappa=\nu/(m+1)$. In the language of Ref.~\cite{ips-puiseux}, such an entry belongs to an upper-$\ell$ Hessenberg perturbation of the Jordan block with $\ell=m+1$. The Puiseux exponent $1/\ell$ of the eigenvalue splitting then reappears as the dynamical exponent $\varkappa=\nu/\ell$, and the corner entry of Eq.~\eqref{eqham} is the case $\ell=n$. When entries with different $\ell$ coexist and $\nu=1$, the scale-covariant fixed point is the one with the largest $\ell$. An entry with $m$ rows below the diagonal then has dimension $2-m\,\varkappa$ in the action, which exceeds the required value $1+\varkappa$ for $\varkappa<1/(m+1)$, and it is therefore irrelevant.

The staircase has a consequence for logarithms. In the correlators, the element $(a,b)$ scales as $|x|^{-(\Delta_a+\bar\Delta_b)}$, and its Fourier transform is a power $k^{(a-b)\nu/n}$ (cf. Sec.~\ref{secgs}). A logarithm can arise only if this exponent is an integer, and it does arise when the integer is negative, since the Fourier integral is then divergent at $k=0$. For $0<|a-b|<n$, an integer exponent requires $\gcd(n,\nu)>1$, which we call the resonance condition. For $\nu=1$, one has $\gcd(n,\nu)=1$ for every $n$, and the correlators contain no logarithms. The resonant case with $n=\nu=2$ is the linear case, with the dispersion $E=\pm\,e^{i\phi/2}\,k$. Its step is $\varkappa=1$ and its dimensions satisfy $\Delta_2=\Delta_1+1$, which is the integer-spaced pair of weights, $h_c=0$ and $h_b=1$, of the fields $c$ and $b$ of the $b\,c$-ghost system treated in Sec.~\ref{secghost}.

Scale invariance fixes less than a CFT does. The two-point function of fields with definite dimensions has the form $\langle\psi_a(x,t)\,\bar\psi_b(0)\rangle=|x|^{-(\Delta_a+\bar\Delta_b)}\,F_{ab}\!\left(t/|x|^{\varkappa}\right)$ with an arbitrary scaling function $F_{ab}$. For $\varkappa=1$ and a relativistic algebra, the Lorentz and special conformal generators determine $F_{ab}$. For $n=2$ and $\nu=1$, the Schr\"odinger group plays this role (cf. Sec.~\ref{sectwo}). For $n\geq 3$ and $\nu=1$, $F_{ab}$ is supplied by the free propagator of Eq.~\eqref{eqres}. The dimensions are fixed only up to a common shift, since $\psi_a\to\check\lambda\,\psi_a$ and $\bar\psi_a\to\check\lambda^{-1}\bar\psi_a$ is a symmetry of the action. Only the differences $\Delta_a-\Delta_b$ and the sums $\Delta_a+\bar\Delta_b$ are therefore physical, and they are what the correlators measure.

\subsection{Interactions and tree-level power counting}
\label{secint}

The staircase of Eq.~\eqref{eqz} fixes the dimensions of the operators that can appear as interactions. The bilinear $\bar\psi_a\,\psi_b$ has dimension $1+(b-a)\,\varkappa$. A quartic operator $\bar\psi_a\,\psi_b\,\bar\psi_c\,\psi_d$ has dimension $2+\left(b-a+d-c\right)\varkappa$ independently of $\Delta_1$, and it is marginal when this equals $1+\varkappa$, that is when
\begin{align}
\left(b-a\right)+\left(d-c\right)=1-\frac{n}{\nu}\,.
\end{align}
It is relevant when the left-hand side is smaller. Grassmann statistics require $a\neq c$ and $b\neq d$, and each independent operator is labelled by the two unordered pairs $\{a,c\}$ and $\{b,d\}$. For $\nu=1$, the condition reads $\left(b+d\right)-\left(a+c\right)=1-n$, and the smallest possible value of the left-hand side is $4-2n$. For $n=2$, the only operator $\bar\psi_1\,\bar\psi_2\,\psi_1\,\psi_2$ has dimension $2$, which exceeds $1+\varkappa=3/2$, and it is irrelevant. For $n=3$, there is exactly one marginal operator, $\bar\psi_2\,\bar\psi_3\,\psi_1\,\psi_2$, with dimension $4/3=1+\varkappa$. For $n=4$, there are two marginal operators and one relevant operator, $\bar\psi_3\,\bar\psi_4\,\psi_1\,\psi_2$, with dimension $1<5/4$. For $n=5$, there are five marginal and three relevant operators. The relevant ones are $\bar\psi_4\,\bar\psi_5\,\psi_1\,\psi_2$ with dimension $4/5$, and $\bar\psi_3\,\bar\psi_5\,\psi_1\,\psi_2$ and $\bar\psi_4\,\bar\psi_5\,\psi_1\,\psi_3$ with dimension $1$, all below $1+\varkappa=6/5$. The marginal ones are $\bar\psi_2\,\bar\psi_5\,\psi_1\,\psi_2$, $\bar\psi_3\,\bar\psi_4\,\psi_1\,\psi_2$, $\bar\psi_3\,\bar\psi_5\,\psi_1\,\psi_3$, $\bar\psi_4\,\bar\psi_5\,\psi_1\,\psi_4$, and $\bar\psi_4\,\bar\psi_5\,\psi_2\,\psi_3$. For $n=6$, the counts are eight marginal and eight relevant operators. In general, relevant quartic operators exist for every $n\geq 4$, and their number grows with $n$. The leading contact interaction is therefore irrelevant for $n=2$, marginal for $n=3$, and relevant for $n\geq 4$ at tree level.

\subsection{Biorthogonal ground state}
\label{secgs}

We fill all single-particle states with $\Re E_s<0$. The equal-time correlation matrix in momentum space is the sum of the projectors over the filled set $\mathcal S(k)$,
\begin{align}
\label{eqC}
C(k)=\sum_{s\in\mathcal S(k)}P_s(k)\,, \quad
C_{ab}(k)=\mathcal E(k)^{a-b}\,c_{a-b}\!\left(\mathcal S(k)\right), \quad
c_m(\mathcal S)=\frac{1}{n}\sum_{s\in\mathcal S}\varsigma^{s\,m}\,,
\end{align}
up to a transposition that depends on the convention for the biorthogonal expectation value. We take $\nu=1$ and $0<\phi<\pi$. Then $\mathcal E(k)=|k|^{1/n}e^{i\vartheta/n}$ with $\vartheta=\phi$ for $k>0$ and $\vartheta=\phi+\pi$ for $k<0$, and the set $\mathcal S$ is constant on each side of $k=0$. Denoting these sets by $\mathcal S_\pm$, we have for $m=a-b\neq 0$ and $\beta=m/n$,
\begin{align}
\label{eqCx}
C_{ab}(x)=\frac{\Gamma(1+\beta)}{2\pi\,|x|^{1+\beta}}\left[A_+\,e^{i\pi(1+\beta)\sgn(x)/2}+A_-\,e^{-i\pi(1+\beta)\sgn(x)/2}\right], \quad
A_\pm=e^{i\,m\,\vartheta_\pm/n}\,c_m\!\left(\mathcal S_\pm\right),
\end{align}
where $\vartheta_+=\phi$ and $\vartheta_-=\phi+\pi$. The derivation uses the integrals
\begin{align}
\label{eqft}
\int_0^\infty dk\,k^{\beta}\,e^{i\,k\,x}=\frac{\Gamma(1+\beta)}{|x|^{1+\beta}}\,e^{i\pi(1+\beta)\sgn(x)/2}\,, \quad
\int_{-\infty}^0 dk\,|k|^{\beta}\,e^{i\,k\,x}=\frac{\Gamma(1+\beta)}{|x|^{1+\beta}}\,e^{-i\pi(1+\beta)\sgn(x)/2}\,,
\end{align}
which hold for $\beta>-1$ and real $x\neq0$ with the convergence factor $e^{-0^+|k|}$ understood, and this condition is satisfied since $|m|<n$. The elements decay as $|x|^{-(\Delta_a+\bar\Delta_b)}=|x|^{-1-(a-b)/n}$, in agreement with the staircase. The slowest decay, $|x|^{-1/n}$, occurs for the corner element $(a,b)=(1,n)$. Its momentum-space form $k^{-(n-1)/n}$ is the square root of the divergence of the Petermann factor in Eq.~\eqref{eqpetdiv}, because $\mathcal K_s$ is controlled by the squared modulus of the large corner element of $P_s$ [cf. Eq.~\eqref{eqproj}]. The diagonal elements are piecewise constant, $C_{aa}(k)=|\mathcal S_\pm|/n$, and a jump $f_+-f_-$ in this value produces
\begin{align}
\label{eqdiag}
C_{aa}(x)=\frac{f_++f_-}{2}\,\delta(x)+\frac{i\,(f_+-f_-)}{2\pi\,x}\,,
\end{align}
with $f_\pm=|\mathcal S_\pm|/n$ and the principal value understood.

\begin{figure}[t!]
\centering
\includegraphics[width=0.75 \linewidth]{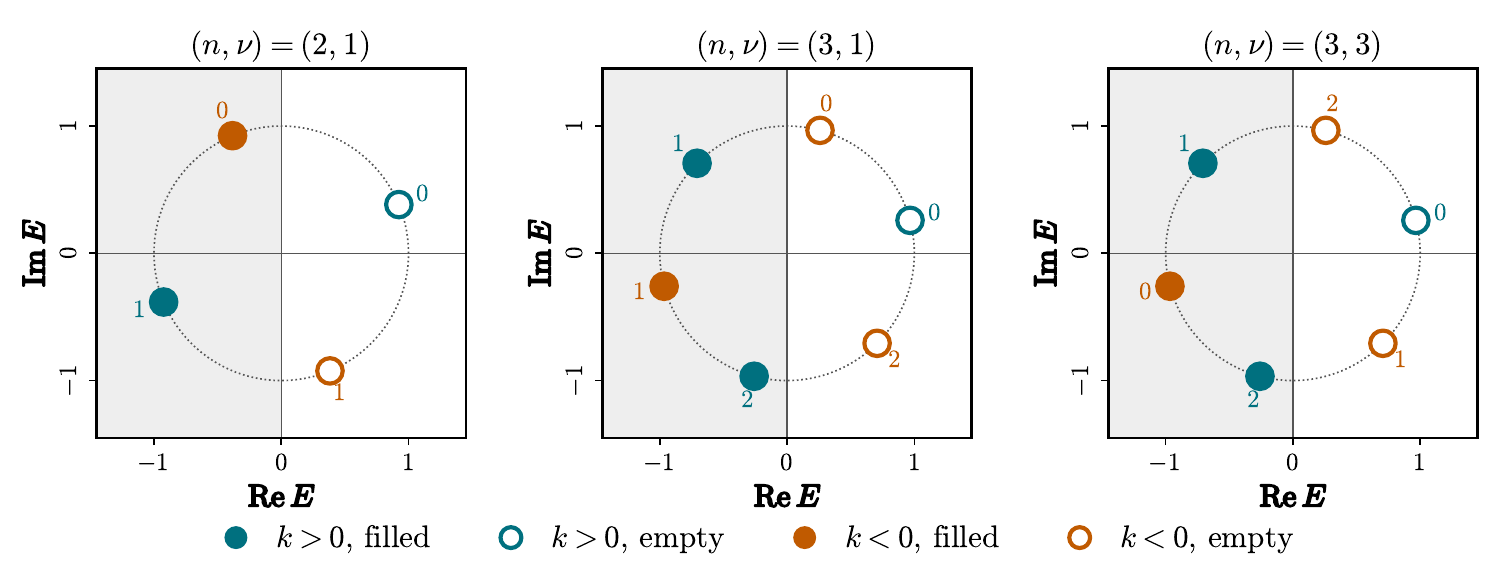}
\caption{\label{figbranches} Local model of Eq.~\eqref{eqham} with $\phi=\pi/4$: roots $E_s$ at $|k|=1$ for $k>0$ (cyan) and $k<0$ (orange), labelled by $s$. Full and open markers denote filled and empty branches, and the shaded half-plane is $\Re E<0$.}
\end{figure}

The amplitudes and phases $A_\pm$ encode the choice of the filled sets $\mathcal S_\pm$, which plays the role of the vacuum. Figure~\ref{figbranches} shows these sets for three representative cases. For $n=2$, the number of filled branches is the same on both sides of the EP, and the vacuum is fixed by analyticity in the lower half of the complex-$k$ plane (cf. Sec.~\ref{sectwo}). For $n\geq 3$, this number can change across the EP. The diagonal jump of Eq.~\eqref{eqdiag} is the analogue of a Fermi point, and it signals that the entropy of a segment can grow logarithmically. The correlators cannot give a central charge, since for $\varkappa\neq 1$ there is no stress tensor to normalise. The entropy of the segment and the Casimir energy are the available measures, and they are studied in Secs.~\ref{secee} and \ref{secfss}.

\section{Resonant exceptional points, $\nu=n$}
\label{secres}

For $n=\nu$, the Bloch Hamiltonian is $H_n(k)=J_n+u\,k^n\lvert n\rangle\langle 1\rvert$, and the many-body Hamiltonian is Eq.~\eqref{eqHreal} with $\nu=n$. The dispersions are $E_s=v_s\,k$ with the complex velocities $v_s=\varsigma^{s}\,u^{1/n}$, and the general solution of Eq.~\eqref{eqsingle} is $\psi_1(x,t)=\sum_{s}F_s(x-v_s\,t)$ with arbitrary functions $F_s$. All $n$ branches are linear, and the Jordan block of $H_n(0)$ is the only place where they are coupled. We call a branch a right mover if $\Re v_s>0$ and a left mover if $\Re v_s<0$, and we denote the numbers of the two kinds by $n_+$ and $n_-$, with $n_++n_-=n$ for generic $\phi$. For even $n$, the velocities come in pairs $v_s$ and $-v_s$, and $n_+=n_-=n/2$. For odd $n$, there are no such pairs, and $n_+-n_-=\pm 1$ with the sign fixed by $\phi$. The filled sets are $\mathcal S_+=\{s:\Re v_s<0\}$ for $k>0$ and its complement $\mathcal S_-$ for $k<0$, and $\mathcal S_+$ consists of $n_-$ consecutive values of $s$ (cf. the right panel of Fig.~\ref{figbranches}). The resonant case serves as a calibration, since the answers are known from the numerical work of Refs.~\cite{chang,prb107,yi-2023} and from the field-theory construction of Ref.~\cite{io-2026}.

For the free theory, we have exactly a set of decoupled chiral fermions at every $k\neq 0$. The Hamiltonian is diagonal in the biorthogonal mode operators $d_{s,k}=l_s\,\Psi_k/\left(l_s\,r_s\right)$ and $f_{s,k}^\dagger=\Psi_k^\dagger\,r_s$ with the energies $v_s\,k$, and the Jordan structure enters only through the normalisation of the local fields. By Eq.~\eqref{eqvec}, the components are $\psi_a=\sum_s\left(v_s\,k\right)^{a-1}d_{s,k}$ and $\bar\psi_b=\frac1n\sum_s\left(v_s\,k\right)^{1-b}f^\dagger_{s,k}$, up to the plane-wave factors. The field $\psi_a$ is the $(a-1)^{\rm th}$ derivative of the chiral field of each species, while $\bar\psi_b$ is its $(b-1)^{\rm th}$ antiderivative. The antiderivatives are defined only after an infrared scale is introduced, and this is the origin of the logarithms. The symmetry is one chiral conformal algebra per species with its own complex velocity. It is not Lorentz invariant for $n\geq 3$, since the $n$ characteristic directions $x-v_s\,t$ are not related by a single boost.

The structure that makes the resonant case work is the factorisation of the single-component operator. For $n=\nu$, the operator of Eq.~\eqref{eqsingle} equals, up to the overall factor $i^n$,
\begin{align}
\partial_t^n-(-1)^n\,u\,\partial_x^n=\prod_{s=0}^{n-1}\left(\partial_t+v_s\,\partial_x\right),
\end{align}
which is a product of $n$ chiral operators with the complex velocities $v_s$. The resonant family is therefore a set of $n$ chiral movers coupled by the Jordan chain, with $n=2$ the SF theory. No such factorisation into first-order operators exists for $\nu<n$, since the operator then contains derivatives of different orders in $t$ and $x$. This is the structural reason why the Puiseux cases are not relativistic.

\subsection{The case $n=\nu=2$ as a symplectic-fermion theory}
\label{secghost}

We first show how the critical NH SSH chain of Ref.~\cite{prb107} fits Eq.~\eqref{eqham} with $n=\nu=2$. On the critical line, its Bloch Hamiltonian is~\cite{prb107}
\begin{align}
\label{eqsshk}
H_k=\begin{pmatrix} i\,\mathfrak a & \eta_k\\ \eta_k^* & -i\,\mathfrak a\end{pmatrix}, \quad \mathfrak a=w-v\,, \quad \eta_k=-w-v\,e^{-i\,k}\,,
\end{align}
and the EP sits at $k=\pi$. Writing $k=\pi+q$, one finds
\begin{align}
\label{eqssh}
H_q=\mathfrak a\left(i\,\sigma_z-\sigma_x\right)+v\,q\,\sigma_y-\frac{v}{2}\,q^2\,\sigma_x+\mathcal O\!\left(q^3\right), \quad E^2=w\,v\,q^2+\mathcal O\!\left(q^3\right).
\end{align}
The first term is nilpotent, and $H_0$ is therefore a Jordan block. In the Jordan basis, write $H_q=\begin{pmatrix} m & \mathfrak j\\ c & -m\end{pmatrix}$ with $\mathfrak j\neq 0$ and with $m$ and $c$ vanishing at $q=0$. The eigenvalues obey $E^2=m^2+\mathfrak j\,c$. Since $E^2$ is quadratic in $q$, the lower-left entry $c$ cannot contain a term linear in $q$, which is the kind of structure discussed in Ref.~\cite{ips-puiseux} and explains why the dispersion is linear and not of the square-root type. The similarity transformation $H_q\to S^{-1}\,H_q\,S$ with $S=\begin{pmatrix} 1 & 0\\ -m/\mathfrak j & 1\end{pmatrix}$ removes the diagonal entry and replaces $c$ by $c+m^2/\mathfrak j=E^2/\mathfrak j$. A further diagonal similarity transformation sets $\mathfrak j$ to unity and the lower-left entry to $E^2=w\,v\,q^2+\mathcal O\!\left(q^3\right)$. Up to these smooth transformations, $H_q$ has the form of Eq.~\eqref{eqham} with $n=\nu=2$ and $u\,k^2\to w\,v\,q^2$. The lattice counterpart of the ghost system is thus a Jordan chain of two components, closed by an entry of second order in the momentum. The real-space Hamiltonian of this chain is that of Ref.~\cite{prb107},
\begin{align}
\hat H=\sum_j\Big[-w\left(a_j^\dagger\,b_j+b_j^\dagger\,a_j\right)-v\left(a_j^\dagger\,b_{j+1}+b_{j+1}^\dagger\,a_j\right)+i\,\mathfrak a\left(a_j^\dagger\,a_j-b_j^\dagger\,b_j\right)\Big]\,,
\end{align}
where $a_j$ and $b_j$ are the fermion operators on the two sublattices of the $j^{\rm th}$ cell. The Fourier convention is, with $L$ the number of cells, $a_j=L^{-1/2}\sum_k e^{-i\,k\,j}\,\tilde a_k$ and likewise for $b_j$, which gives $H_k$ above. We use this convention for all the real-space forms below, except where stated otherwise. The spectrum is $E^2=|\eta_k|^2-\mathfrak a^2=4\,w\,v\cos^2(k/2)$ on the critical line $\mathfrak a=w-v$. Reference~\cite{chang} studies the Bloch Hamiltonian
\begin{align}
H^{\rm C}_k=\begin{pmatrix} i\,\mathfrak a & w\,e^{-i\,k}+v \\ w\,e^{i\,k}+v & -i\,\mathfrak a\end{pmatrix}
\end{align}
with real $\mathfrak a$, $v$, and $w$. It has the same spectrum, $E^2=w^2+v^2+2\,w\,v\cos k-\mathfrak a^2$, and its EPs at $k=\pi$ occur for $w-v=\pm\,\mathfrak a$.

The linear case of Ref.~\cite{io-2026} is defined by the continuum action~\cite{io-2026}
\begin{align}
S=\int dt\,dx\Big[&i\,\psi_+^\dagger\left(\partial_t+v_0\,\partial_x\right)\psi_++i\,\psi_-^\dagger\left(\partial_t-v_0\,\partial_x\right)\psi_- -\Upsilon\,\psi_+^\dagger\,\psi_--\tilde u\left(\partial_x\psi_-^\dagger\right)\left(\partial_x\psi_+\right)\Big]\,,
\end{align}
with a real velocity $v_0$ and with $\Upsilon$ and $\tilde u$ breaking Hermiticity. Its critical lattice realisation is $\hat H_{\rm EP}=\sum_j h_j$~\cite{io-2026}, with
\begin{align}
h_j=-\left[t_{\rm h}+(-1)^j\,\delta\right]\left(c_{j+1}^\dagger\,c_j+c_j^\dagger\,c_{j+1}\right)-(-1)^j\,\mu_{\rm s}\,c_j^\dagger\,c_j\,, \quad \mu_{\rm s}=2\,i\,\delta\,,
\end{align}
where $t_{\rm h}$ and $\delta$ are real. The continuum parameters are $v_0=2\,t_{\rm h}$, $\Upsilon=4\,i\,\delta$, and $\tilde u=i\,\delta$. In the two-component basis of the momenta $p-\pi/2$ and $p+\pi/2$ of the doubled unit cell, the Bloch Hamiltonian is
\begin{align}
H(p)=\begin{pmatrix} -2\,t_{\rm h}\sin p & -2\,i\,\delta\,(1-\cos p) \\ -2\,i\,\delta\,(1+\cos p) & 2\,t_{\rm h}\sin p\end{pmatrix}, \quad E(p)=\pm\,v_{\rm F}\sin p\,,
\end{align}
with $v_{\rm F}=2\sqrt{t_{\rm h}^2-\delta^2}$, in the Fourier convention stated above. At $p=\pi$, one has $H(\pi)=\begin{pmatrix}0&-4\,i\,\delta\\0&0\end{pmatrix}$, which is a Jordan block. For $p=\pi+q$, the diagonal entries are $\pm\,2\,t_{\rm h}\,q$ and the lower-left entry is $-i\,\delta\,q^2+\mathcal O\!\left(q^4\right)$. This is the structure used for Eq.~\eqref{eqssh}, and the model is therefore of the form of Eq.~\eqref{eqham} with $n=\nu=2$ up to a smooth similarity transformation.

For $n=\nu=2$, the Bloch Hamiltonian is $H_2(k)=\begin{pmatrix}0&1\\u\,k^2&0\end{pmatrix}$, and Eq.~\eqref{eqHreal} reads
\begin{align}
\hat H=\int dx\left[\psi_1^\dagger\,\psi_2-u\,\psi_2^\dagger\,\partial_x^2\,\psi_1\right].
\end{align}
Equation~\eqref{eqsingle} becomes
\begin{align}
\label{eqwave}
\left(\partial_t^2-u\,\partial_x^2\right)\psi_1=0\,,
\end{align}
which is a wave equation with the complex velocity $u^{1/2}=e^{i\phi/2}$. The action follows by solving the constraints. The variation of Eq.~\eqref{eqact} with respect to $\bar\psi_1$ gives $\psi_2=i\,\partial_t\psi_1$, and the variation with respect to $\psi_2$ gives $\bar\psi_1=-i\,\partial_t\bar\psi_2$. Writing $\chi=\psi_1$ and $\bar\chi=\bar\psi_2$, the remaining action is
\begin{align}
\label{eqSF}
S=\int dt\,dx\left[\partial_t\bar\chi\,\partial_t\chi-u\,\partial_x\bar\chi\,\partial_x\chi\right]\,.
\end{align}
For $u=1$, this is the action of a pair of Grassmann scalars with a relativistic kinetic term, namely the SF theory with $c=-2$, and Eq.~\eqref{eqSF} is its version with a complex velocity. The phase $\phi$ does not change the equal-time correlation matrix, apart from the similarity transformation $\mathrm{diag}\left(1,e^{i\phi/2}\right)$, and the entropy is therefore independent of it.

The occupied branch of the linear case (cf. Sec.~\ref{secgs}) is $\Eo=-e^{i\phi/2}\,|k|$, and the elements of the projector onto it are
\begin{align}
\label{eqlin}
C_{12}(k)=\frac{1}{2\,\Eo}=-\frac{e^{-i\phi/2}}{2\,|k|}\,, \quad C_{21}(k)=\frac{\Eo}{2}=-\frac{e^{i\phi/2}}{2}\,|k|\,.
\end{align}
With an infrared cut-off $L_0$, their Fourier transforms are
\begin{align}
C_{12}(x)\simeq -\frac{e^{-i\phi/2}}{2\pi}\,\ln \!\left( \frac{L_0}{|x|} \right), \quad
C_{21}(x)=\frac{e^{i\phi/2}}{2\pi\,x^2}\,,
\end{align}
up to an additive constant in the first expression. The same $1/|k|$ divergence of the correlation matrix is found for the critical NH SSH chain, whose dispersion near $k=\pi$ is linear in $|k-\pi|$ and whose Hamiltonian is defective there \cite{prb107}. A logarithmic two-point function accompanied by an $x^{-2}$ partner is the pattern expected of a weight-$0$ and weight-$1$ pair in a logarithmic CFT \cite{gurarie}. The Jordan block of the single-particle Hamiltonian therefore turns into a logarithmic structure only at resonance. Away from resonance, it produces fractional dimensions and a Petermann divergence instead, and the Puiseux family of Sec.~\ref{secpui} has no logarithms.

The correlators of Ref.~\cite{io-2026} follow from the same projector. For the action above, the Bloch Hamiltonian is
\begin{align}
H_{\rm c}(p)=\begin{pmatrix}v_0\,p&\Upsilon\\\tilde u\,p^2&-v_0\,p\end{pmatrix}, \quad E^2=v_{\rm F}^2\,p^2\,, \quad v_{\rm F}^2=v_0^2+\tilde u\,\Upsilon\,,
\end{align}
which agrees with $H(\pi+p)$ of the lattice model at leading order in each entry, up to the gauge transformation $\mathrm{diag}(1,-1)$. The projector onto the filled branch $-v_{\rm F}\,|p|$ is $C=\frac12-H_{\rm c}/\left(2\,v_{\rm F}\,|p|\right)$. Its elements are $C_{12}=-\Upsilon/\left(2\,v_{\rm F}\,|p|\right)$, $C_{21}=-\tilde u\,|p|/\left(2\,v_{\rm F}\right)$, and $C_{11}=\frac12-v_0\,\sgn(p)/\left(2\,v_{\rm F}\right)$. Their Fourier transforms are, up to an additive constant in the first one, $\Upsilon\ln|x|/\left(2\pi\,v_{\rm F}\right)$, $\tilde u/\left(2\pi\,v_{\rm F}\,x^2\right)$, and $\frac12\,\delta(x)-i\,v_0/\left(2\pi\,v_{\rm F}\,x\right)$ for the diagonal element. These are the equal-time correlators of Ref.~\cite{io-2026}, with the same coefficients. The $1/x$ tails are the image of the diagonal term $v_0\,p\,\sigma_z$, which the similarity transformation described below Eq.~\eqref{eqssh} removes. After this transformation, the lower-left entry is $v_{\rm F}^2\,p^2/\Upsilon$ instead of $\tilde u\,p^2$. The amplitude of the $x^{-2}$ term changes, while the logarithm and the Jordan structure do not. Reference~\cite{io-2026} constructs the Virasoro algebra with $c=-2$ from an improved traceless energy-momentum tensor and obtains the staggered modules and the indecomposability parameters, which we do not rederive. It also stresses that the model consists of conventional fermions and not of the anticommuting scalars of the SF theory. The local operator content and the extended chiral algebra can therefore differ even though the Virasoro data coincide, and the reduction to Eq.~\eqref{eqSF} refers to the sector generated by $\psi_1$ and $\bar\psi_2$ and their derivatives.

The dictionary with the ghost system of Ref.~\cite{prb107} follows from Eq.~\eqref{eqz}, which gives $\varkappa=1$, $\Delta_2=\Delta_1+1$, and $\bar\Delta_2=-\Delta_1$. With $\Delta_1=0$, the fields $\chi=\psi_1$ and $\bar\chi=\bar\psi_2$ have weight zero, while $\psi_2=i\,\partial_t\chi$ and $\bar\psi_1=-i\,\partial_t\bar\chi$ have weight one. These are the fields $c$ and $b$, with $h_c=0$ and $h_b=1$, of the ghost action. The equal-time correlators of Eq.~\eqref{eqlin} read $\langle\chi\,\bar\chi\rangle\sim\ln|x|$ and $\langle\partial_t\chi\,\partial_t\bar\chi\rangle\sim x^{-2}$, which is the pattern of a weight-zero field with its weight-one derivative. The logarithm requires the infrared scale $L_0$. This is the usual feature of the zero-mode sector of the SF theory, and it is the origin of the Jordan cell in the dilatation operator of a logarithmic CFT \cite{gurarie}. On the lattice, it is the image of the Jordan block of $H_q$ in Eq.~\eqref{eqssh}.

For $n=\nu=2$, the action of Eq.~\eqref{eqSF} is the SF theory in the complex characteristic coordinates of Eq.~\eqref{eqwave}. The Virasoro generators are bilinears in the derivatives of $\chi$ and $\bar\chi$ with respect to these coordinates. The descendants sit at integer levels and are built from the modes $\chi_{-m}$ and $\bar\chi_{-m}$ with $m\geq 1$, while the action of $L_0$ on the zero-mode sector has the Jordan cell that is the logarithmic partner.

The central charge enters through the finite-size spectrum. For periodic boundary conditions, the SF theory has zero modes and a lowest weight $\Delta_{\min}=0$, and the effective central charge $c_{\rm eff}=c-24\,\Delta_{\min}$ equals $-2$. For antiperiodic boundary conditions, the lowest weight is $\Delta_{\min}=-1/8$, and the effective central charge equals $1$ (see Ref.~\cite{yi-2023}). These statements explain why the numerics of Refs.~\cite{prb107,yi-2023} find $c=-2$ on a ring whose momentum grid is shifted from the EP by an infinitesimal amount, and the free-fermion value $c=1$ on an antiperiodic grid. The first statement is tested with the resonant regulator in Sec.~\ref{secee}, and both follow directly from the dispersion in Sec.~\ref{secfss}.

\subsection{The resonant family $n=\nu\geq 3$}
\label{secresfam}

The correlators follow from Eq.~\eqref{eqC}. Since $\mathcal S_-$ is the complement of $\mathcal S_+$, and since $\sum_s\varsigma^{s\,m}=0$ for $m\neq 0$, one finds for $m=a-b\neq 0$
\begin{align}
\label{eqCres}
C_{ab}(k)=c_m^{+}\,\left(u^{1/n}\,k\right)^{m}\sgn(k)\,, \quad c_m^{+}=\frac{1}{n}\sum_{s\in\mathcal S_+}\varsigma^{s\,m}\,,
\end{align}
and $C_{aa}(k)=n_\mp/n$ for $\pm k>0$. Writing $\mathcal S_+=\{s_0,\dots,s_0+n_--1\}$, the geometric sum gives
\begin{align}
c_m^{+}=\frac{\varsigma^{s_0\,m}\left(1-\varsigma^{n_-\,m}\right)}{n\left(1-\varsigma^{m}\right)}\,.
\end{align}
This vanishes if and only if $n_-\,m$ is a multiple of $n$. For even $n$, where $n_-=n/2$, this happens for every even $m\neq 0$, and only the elements with odd $a-b$ are nonzero. For odd $n$, the coefficient never vanishes for $0<|m|<n$, because $2\,n_-=n\pm 1$ is coprime to $n$. The Fourier transforms follow from Eq.~\eqref{eqft} and its analytic continuation in the exponent. For $m>0$, the elements are pure powers,
\begin{align}
\label{eqCresx}
C_{ab}(x)=c_m^{+}\,u^{m/n}\times\begin{cases}
-\dfrac{\Gamma(1+m)\,\sin \!\left( \pi\,m/2 \right)}{\pi\,|x|^{1+m}} & \text{ for } m \text{ odd} \\[3mm]
\dfrac{i\,\Gamma(1+m)\,\cos \!\left( \pi\,m/2 \right)}{\pi}\,\dfrac{\sgn(x)}{|x|^{1+m}} & \text{ for } m \text{ even}
\end{cases},
\end{align}
in agreement with the exponent $\Delta_a+\bar\Delta_b=1+m$ of the staircase. For $m=-j<0$, the integrals diverge at $k=0$, and the elements contain a logarithm multiplied by a polynomial,
\begin{align}
\label{eqClog}
C_{ab}(x)=c_{-j}^{+}\,u^{-j/n}\left[\mathfrak l_j\,x^{j-1}\ln\lvert x\rvert+\mathrm{polynomial}\right], \quad
\mathfrak l_j=\begin{cases}
-\dfrac{(-1)^{(j-1)/2}}{\pi\,(j-1)!} & \text{ for } j \text{ odd} \\[3mm]
\dfrac{i\,(-1)^{j/2}}{\pi\,(j-1)!} & \text{ for } j \text{ even}
\end{cases}.
\end{align}
We have checked these coefficients for $n=4$ on the lattice. The corner entry $u\,k^4$ of $H_4(k)$ is replaced by a hopping of range two,
\begin{align}
\label{eqH4lat}
H_4(k)=J_4+u\,f_4(k)\,\lvert 4\rangle\langle 1\rvert\,, \quad f_4(k)=\left[2\sin \!\left( \frac{k}{2} \right)\right]^4=6-4\left(e^{i\,k}+e^{-i\,k}\right)+e^{2\,i\,k}+e^{-2\,i\,k}\,,
\end{align}
for which $E_s=\varsigma^{s}\,u^{1/4}\,2\sin \!\left( \frac{k}{2} \right)$. For $\phi=\pi/4$, the coefficients of $\ln|x|$ in $C_{12}$ ($j=1$) and of $x^2\ln|x|$ in $C_{14}$ ($j=3$) agree with Eq.~\eqref{eqClog} at large separations, and the elements with $a-b=\pm 2$ vanish identically, as stated above.

Two features distinguish the family. First, every correlator contains at most one power of the logarithm. The Jordan cells of the dilatation operator that link the fields $\psi_a$ and $\bar\psi_b$ therefore have rank two, and not rank $n$, although the Jordan block of the single-particle Hamiltonian has size $n$. Second, the diagonal elements have the jump $\left(n_--n_+\right)/n$ across $k=0$, and Eq.~\eqref{eqdiag} gives $C_{aa}(x)=\frac12\,\delta(x)+i\,(n_--n_+)/(2\pi\,n\,x)$. This tail is absent for even $n$ and present for odd $n$.

The central-charge content is read off from the ring spectrum of Sec.~\ref{secfss}. Equation~\eqref{eqE0n} is the sum of one term per species. The right movers contribute $-\pi\,v_s/(12\,L)$ and the left movers contribute $+\pi\,v_s/(12\,L)$, which is the Casimir energy of a chiral complex fermion with $c=1$ and the velocity $\sgn\!\left(\Re v_s\right)v_s$. On the antiperiodic ring of length $L$, the same sums regularised by the Hurwitz zeta function $\zeta(z,\varepsilon)$ give the ground-state momentum,
\begin{align}
\label{eqP0}
P_0=\frac{2\pi}{L}\,\zeta\!\left(-1,\tfrac12\right)\left(n_--n_+\right)=-\frac{2\pi}{L}\,\frac{n_+-n_-}{24}\,.
\end{align}
This is the momentum of a theory with $c_R=n_+$ and $c_L=n_-$, namely $-(2\pi/L)\,(c_R-c_L)/24$, and it vanishes for even $n$. The theory consists of $n_+$ right-moving and $n_-$ left-moving chiral complex fermions with complex velocities. For even $n$ it is non-chiral, and for odd $n$ it has the chiral imbalance $c_R-c_L=\pm 1$, which also produces the tail of $C_{aa}(x)$. The periodic ring changes each species from $c=1$ to $c_{\rm eff}=-2$, as for $n=2$. The Jordan block only adds the zero-mode sector with the logarithms of Eq.~\eqref{eqClog}.

\section{Galilean contraction of the resonant theories}
\label{secgca}

For $n=2$, the resonant theory has two chiral Virasoro algebras with the velocities $\pm\mathsf v$, where $\mathsf v=u^{1/2}$ [cf. Eq.~\eqref{eqwave}]. Two Virasoro copies contract to the GCA \cite{bagchi-gopakumar, ips-gca}, which in $(1+1)$d is isomorphic to the Carrollian conformal algebra \cite{bagchi-bms, duval-carroll}. Reference~\cite{ips-gca} has obtained its quantum version as a limit of non-unitary CFTs with large central charges of opposite sign, and, to our knowledge, no lattice Hamiltonian has been associated with it. The resonant chains are non-unitary and defective, and we ask if they realise any sector of the GCA. The answer is a sector in which the rapidity (the boost eigenvalue) and the boost central charge vanish, and the GCA module reduces to a Virasoro module (cf. Sec.~5.2 of Ref.~\cite{ips-gca}). The contraction is exact, and the Jordan block supplies the logarithms and a nilpotent Hamiltonian. The sector with non-zero rapidity is not reached.

\subsection{Contraction of the two chiral algebras}
\label{secgcacontr}

The solutions of Eq.~\eqref{eqwave} are $F_+(x-\mathsf v\,t)+F_-(x+\mathsf v\,t)$. With the characteristic times $\mathsf T_\pm=t\mp x/\mathsf v$, the chiral Witt fields are $\mathcal L^{\pm}_m=-\mathsf T_\pm^{m+1}\,\partial_{\mathsf T_\pm}$, where $\partial_{\mathsf T_\pm}=\frac12\left(\partial_t\mp\mathsf v\,\partial_x\right)$. In the quantum theory, they are the Virasoro generators of the right- and left-moving sectors, with the central charges $c_R$ and $c_L$. The combinations
\begin{align}
\label{eqDB}
\mathcal D_m=\mathcal L^{+}_m+\mathcal L^{-}_m\,, \quad \mathcal B_m=\frac{1}{\mathsf v}\left(\mathcal L^{+}_m-\mathcal L^{-}_m\right)
\end{align}
obey
\begin{align}
\label{eqgcaalg}
& \left[\mathcal D_m,\mathcal D_n\right]=\left(m-n\right)\mathcal D_{m+n}+\frac{c_R+c_L}{12}\,m\left(m^2-1\right)\delta_{m+n,0}\,, \quad
\left[\mathcal D_m,\mathcal B_n\right]=\left(m-n\right)\mathcal B_{m+n}+\frac{c_R-c_L}{12\,\mathsf v}\,m\left(m^2-1\right)\delta_{m+n,0}\,, \nn &
\left[\mathcal B_m,\mathcal B_n\right] =\frac{1}{\mathsf v^{2}}\left[\left(m-n\right)\mathcal D_{m+n}+\frac{c_R+c_L}{12}\,m\left(m^2-1\right)\delta_{m+n,0}\right].
\end{align}
At large $|\mathsf v|$, they become
\begin{align}
\label{eqDBlim}
\mathcal D_m=-t^{m+1}\,\partial_t-(m+1)\,t^{m}\,x\,\partial_x+\mathcal O\!\left(\mathsf v^{-2}\right), \quad \mathcal B_m=t^{m+1}\,\partial_x+\mathcal O\!\left(\mathsf v^{-2}\right),
\end{align}
which generate the GCA [see Eq.~(2.3) of Ref.~\cite{ips-gca}, and Appendix~\ref{appgca} for the derivation], with the central charges $(c_R+c_L)/12$ and $(c_R-c_L)/(12\,\mathsf v)$. For the SF theory, $c_R=c_L=-2$, and the second one vanishes. A primary with the chiral weights $h_R$ and $h_L$ has the dimension $\Delta=h_R+h_L$ and the rapidity $\mathfrak b=\left(h_R-h_L\right)/\mathsf v$ up to a sign, which is its $\mathcal B_0$ eigenvalue [cf. Eq.~(3.6) of Ref.~\cite{ips-gca}].

The limit $|\mathsf v|\to\infty$ is not a limit of the model. The similarity transformation $\mathrm{diag}\left(1,u^{-1/n},\dots,u^{-(n-1)/n}\right)$ maps $H_n(k)$ to $u^{1/n}$ times its form at $u=1$ (cf. Appendix~\ref{appgca4}), and $u$ enters only as an overall complex factor of the energy. The limit selects the window $|x|\ll|\mathsf v\,t|$ of the correlators. Evolving the correlation matrix of the filled branch $\Eo=-\mathsf v\,|k|$ as $C(k,t)=e^{-i\,H_2(k)\,t}\,C(k)$ and using the Fourier transforms of Eq.~\eqref{eqlin} gives
\begin{align}
\label{eqCxt}
C_{12}(x,t)=\frac{1}{4\pi\,\mathsf v}\ln \!\left( \frac{x^2-\mathsf v^2\,t^2}{L_0^2} \right), \quad C_{21}(x,t)=\frac{\mathsf v\left(x^2+\mathsf v^2\,t^2\right)}{2\pi\left(x^2-\mathsf v^2\,t^2\right)^2}\,,
\end{align}
with the additive constant of Eq.~\eqref{eqlin}, which is recovered at $t=0$. For $|x|\ll|\mathsf v\,t|$, these become $C_{12}\simeq(2\pi\,\mathsf v)^{-1}\ln t$ and $C_{21}\simeq(2\pi\,\mathsf v\,t^2)^{-1}$ up to constants. For $|x|\gg|\mathsf v\,t|$, they become $C_{12}\simeq(2\pi\,\mathsf v)^{-1}\ln|x|$ and $C_{21}\simeq\mathsf v/(2\pi\,x^2)$. By Eq.~\eqref{eqz}, the pair $(\psi_1,\bar\psi_2)$ has the weights $(0,0)$ and the pair $(\psi_2,\bar\psi_1)$ has the weights $(1,1)$. Both windows are therefore GCA two-point functions $\mathsf T^{-2\Delta}$ with vanishing rapidity $\mathfrak b$, where the GCA time $\mathsf T$ is $t$ in the first window and $x$ in the second. The weight-zero function is a logarithm, the Jordan cell of $\mathcal D_0$. The general form is $\mathsf T^{-2\Delta}\exp\left(2\,\mathfrak b\,\mathsf X/\mathsf T\right)$, with $\mathsf X$ the GCA space coordinate (cf. Eq.~(4.8) of Ref.~\cite{ips-gca}). Its exponent is of first order in the other coordinate, whereas Eq.~\eqref{eqCxt} depends on it only at the relative order $x^2/(\mathsf v^2\,t^2)$ in the first window and $\mathsf v^2\,t^2/x^2$ in the second. This is the order at which $[\mathcal B_m,\mathcal B_n]$ stops vanishing, and it means $\mathfrak b=0$.

The second window is the Carrollian contraction. With $\mathsf X_\pm=x\mp\mathsf v\,t$ and $\mathcal L'^{\pm}_m=-\mathsf X_\pm^{m+1}\,\partial_{\mathsf X_\pm}$, the combinations $\mathcal D^{\rm C}_m=\mathcal L'^{+}_m+\mathcal L'^{-}_m$ and $\mathcal B^{\rm C}_m=\mathsf v\left(\mathcal L'^{+}_m-\mathcal L'^{-}_m\right)$ obey Eq.~\eqref{eqgcaalg} with $\mathsf v\to1/\mathsf v$. For $u\to0$, they become
\begin{align}
\label{eqDBC}
\mathcal D^{\rm C}_m=-x^{m+1}\,\partial_x-(m+1)\,x^{m}\,t\,\partial_t\,, \quad \mathcal B^{\rm C}_m=x^{m+1}\,\partial_t\,,
\end{align}
which are the generators of Eq.~\eqref{eqDBlim} with $t$ and $x$ exchanged. Their central terms are $(c_R+c_L)/12$ and $\mathsf v\,(c_R-c_L)/12$, and only the first survives.

\subsection{Carrollian realisation at the Jordan point}
\label{secgcacarroll}

The second window has a Hamiltonian meaning. At $u=0$, $H_n(k)=J_n$ for every $k$, and Eq.~\eqref{eqact} reduces to
\begin{align}
S_0=\int dt\,dx\;\bar\psi_a\left[i\,\partial_t\,\delta_{ab}-\left(J_n\right)_{ab}\right]\psi_b\,.
\end{align}
Since $S_0$ has no spatial derivative, $x$ is only a label. For arbitrary functions $a(x)$ and $b(x)$, with $a'=\mathrm d a/\mathrm d x$, consider
\begin{align}
\label{eqBMS}
\delta\psi_a=-\left[a\,\partial_x+\left(a'\,t+b\right)\partial_t+\Delta_a\,a'\right]\psi_a\,, \quad \delta\bar\psi_a=-\left[a\,\partial_x+\left(a'\,t+b\right)\partial_t+\bar\Delta_a\,a'\right]\bar\psi_a\,.
\end{align}
The Lagrangian density $\mathfrak L_0$ of $S_0$ changes by $-\partial_x\left(a\,\mathfrak L_0\right)-\partial_t\left[\left(a'\,t+b\right)\mathfrak L_0\right]$ if and only if $\Delta_a+\bar\Delta_a=1$ and $\Delta_{a+1}-\Delta_a=1$. These are the conditions of Eq.~\eqref{eqz} with $\varkappa=1$, and any other step makes the Jordan term non-invariant. The choices $a=x^{m+1}$ with $b=0$, and $a=0$ with $b=-x^{m+1}$, give $\mathcal D^{\rm C}_m$ and $\mathcal B^{\rm C}_m$ of Eq.~\eqref{eqDBC}, now acting with the weights $\Delta_a$ and $\bar\Delta_a$, and they obey the GCA relations for every $n$.

Two features link this realisation to the representation theory of the GCA. First, $\mathcal B^{\rm C}_{-1}=\partial_t$ is the Hamiltonian $\hat H_0=\int dx\,\bar\psi_a\left(J_n\right)_{ab}\psi_b$, which is nilpotent because $J_n$ is. The translation along the GCA space is thus a null generator, as for a primary with vanishing rapidity (cf. Sec.~5 of Ref.~\cite{ips-gca}). Second, on shell, $\mathcal B^{\rm C}_0=x\,\partial_t\to-i\,x\,J_n$, which is not diagonalisable. Reference~\cite{ips-gca} compares the non-diagonalisable boost generator to logarithmic CFT [cf. Eq.~(5.5) therein], and here it originates in the Jordan chain.

The invariance of $S_0$ concerns the action and the equations of motion. The flat band $E=0$ at $u=0$ admits no vacuum defined by $\Re E<0$, and Eq.~\eqref{eqCxt} requires $u\neq0$. For $n=2$, the term $u\,\bar\psi_2\,\partial_x^{2}\,\psi_1$ restores the two Virasoro algebras, with the deformation parameter $\mathsf v^2=u$ in the Carrollian form of Eq.~\eqref{eqgcaalg}, which is negligible for $|x|\gg|\mathsf v\,t|$. The equal-time correlators of Eq.~\eqref{eqlin} lie in this window, and they are the two-point functions of the weight-zero and weight-one primaries with the GCA time $x$. For $n\geq 3$, the characteristic directions are not related by a single boost, and the deformation at finite $u$ is not examined.

\subsection{Limits of the realisation}
\label{secgcalimits}

The fields $\psi_1$ and $\bar\psi_2$ have $h_R=h_L=0$. The fields $\psi_2=i\,\partial_t\psi_1$ and $\bar\psi_1$ are sums of chiral derivatives with $h_R-h_L=\pm1$, and their rapidity $\pm1/\mathsf v$ vanishes in the contraction. A finite rapidity at finite weight needs $h_R\simeq-h_L\sim\mathsf v$, which free chiral fermions cannot supply. Improving the right- and left-moving stress tensors independently gives the weights $(\tilde\lambda,1-\tilde\lambda)$ of a $b\,c$ system and the central charge $1-3\left(2\tilde\lambda-1\right)^2$. A finite boost central charge at finite $c_R+c_L$ requires $\tilde\lambda_R^2\simeq-\tilde\lambda_L^2\sim\mathsf v$, and hence $\tilde\lambda_R\sim\mathsf v^{1/2}$ and a rapidity of order $\mathsf v^{-1/2}$ for the fundamental fields. Finite weights, rapidity, and central charges are therefore incompatible for any common shift of Eq.~\eqref{eqz}. For odd $n$, $c_R-c_L=\pm1$ gives a boost central charge of order $\mathsf v^{-1}$, which also vanishes. The realisation is thus the sector with $\mathfrak b=0$ and a vanishing boost central charge, to which the Jordan structure adds the logarithmic partners and the nilpotent generators.

The Puiseux class does not inherit the GCA. For $\nu<n$, the corner term of Eq.~\eqref{eqact} fixes $\varkappa=\nu/n\neq1$, and the Jordan term is not invariant under Eq.~\eqref{eqBMS}. The Schr\"odinger case $(n,\nu)=(2,1)$ is treated in Sec.~\ref{sectwo}.

\section{Puiseux exceptional points, $\nu=1$}
\label{secpui}

For $\nu=1$, the resonance condition is never met, and the dimensions of the staircase are fractional. The correlators are pure powers, and the structure of the filled state depends on whether the number of filled branches changes across the EP. We first treat the minimal case of two bands, and then the three-band model, in which the number of filled branches does change.

\subsection{Two bands}
\label{sectwo}

For $n=2$ and $\nu=1$, the Bloch Hamiltonian is $H_2(k)=\begin{pmatrix}0&1\\u\,k&0\end{pmatrix}$, and Eq.~\eqref{eqeig} gives $E=\pm\,e^{i\phi/2}\sqrt{k}$. For $0<\phi<\pi$, the filled branch is $-e^{i\phi/2}\sqrt{k}$ for $k>0$ and $+\,i\,e^{i\phi/2}\sqrt{|k|}$ for $k<0$. Both are given by the single analytic expression
\begin{align}
\label{eqEo}
\Eo(k)=-e^{i\phi/2}\,(k-i0)^{1/2}\,,
\end{align}
which is the principal root continued into the lower half of the complex-$k$ plane. The correlation matrix is
\begin{align}
\label{eqC2}
C(k)=\frac12\begin{bmatrix} 1 & 1/\Eo(k) \\ \Eo(k) & 1\end{bmatrix}.
\end{align}
The filling does not change across $k=0$, and the diagonal elements are constant, but the off-diagonal element diverges. The Fourier transform follows from the boundary value of the function $(k-i0)^{-\mu}$, which is analytic in the lower half-plane,
\begin{align}
\label{eqftana}
\int\frac{dk}{2\pi}\,e^{i\,k\,x}\,(k-i0)^{-\mu}=\frac{e^{i\pi\mu/2}}{\Gamma(\mu)}\,\theta(x)\,x^{\mu-1}\,,
\end{align}
where the right-hand side is understood as a finite part for $\mu\leq 0$. Setting $\mu=1/2$ and $\mu=-1/2$, with $\Gamma(-1/2)=-2\sqrt{\pi}$, we obtain
\begin{align}
\label{eqC2x}
C_{12}(x)=-\frac{e^{-i\phi/2+i\pi/4}}{2\sqrt{\pi}}\,\frac{\theta(x)}{x^{1/2}}\,, \quad
C_{21}(x)=\frac{e^{i\phi/2-i\pi/4}}{4\sqrt{\pi}}\,\frac{\theta(x)}{x^{3/2}}\,.
\end{align}
Both are supported on $x>0$, in agreement with Eq.~\eqref{eqCx}, in which the two terms in the bracket cancel for $x<0$ when $n=2$. The one-sidedness follows from the analyticity of $\Eo$ and $1/\Eo$ in the lower half-plane.

The structure agrees with the numerical findings of Ref.~\cite{yi-2023} for the square-root case, whose model we recall. Its Hamiltonian is~\cite{yi-2023}
\begin{align}
\hat H=\sum_j\Big[&w_1\,c_{j+1,A}^\dagger\,c_{j,B}+w_2\,c_{j,B}^\dagger\,c_{j+1,A}+v_1\,c_{j,A}^\dagger\,c_{j,B}+v_2\,c_{j,B}^\dagger\,c_{j,A} 
+\upsilon\left(c_{j,A}^\dagger\,c_{j,A}-c_{j,B}^\dagger\,c_{j,B}\right)\Big]\,,
\end{align}
with complex parameters $w_{1,2}$, $v_{1,2}$, and $\upsilon$. This reference uses the opposite Fourier convention, with $N$ the number of cells, $c_j=N^{-1/2}\sum_k e^{i\,k\,j}\,c_k$, and the Bloch Hamiltonian is
\begin{align}
h(k)=\begin{pmatrix}\upsilon & w_1\,e^{-i\,k}+v_1 \\ w_2\,e^{i\,k}+v_2 & -\upsilon\end{pmatrix}, \quad
E^2=\Sigma_0+\Sigma_1\cos k+i\,\varpi\sin k\,,
\end{align}
where $\Sigma_0=w_1\,w_2+v_1\,v_2+\upsilon^2$, $\Sigma_1=w_2\,v_1+w_1\,v_2$, and $\varpi=w_2\,v_1-w_1\,v_2$. For $\Sigma_0=\Sigma_1$, the point $k=\pi$ is an EP, since $h(\pi)$ is then nilpotent and nonzero for generic parameters. Writing $k=\pi+q$, one finds $E^2=-i\,\varpi\,q+\mathcal O\!\left(q^2\right)$ for $\varpi\neq 0$, which is the square-root case. For $\varpi=0$, one finds $E^2=\Sigma_1\left(1+\cos k\right)\simeq\Sigma_1\,q^2/2$, which is the linear case. In the square-root case, the dispersion near the EP is $\pm\sqrt{-i\,\varpi\,q}$, which corresponds to the phase $u=-i\,\varpi/|\varpi|$ in the momentum $q$ of that reference, and hence to $\phi=\pm\pi/2$ when $\varpi$ is real. With the momentum shift $\delta\kappa$ that regularises the EP, the diagonal elements of the correlation matrix equal $1/2$, one off-diagonal element grows as $\delta\kappa^{-1/2}$, and the other vanishes as $\delta\kappa^{1/2}$. These are the scalings of $1/\Eo$ and $\Eo$ in Eq.~\eqref{eqC2}.

The single-component equation \eqref{eqsingle} reads $i\,\partial_x\psi_1=u^{-1}\,\partial_t^2\,\psi_1$. This is a free Schr\"odinger equation for a particle of complex mass $-u/2$, with the coordinate $x$ playing the role of time and the coordinate $t$ playing the role of position. The free theory therefore has the full Schr\"odinger symmetry, consisting of translations, Galilean boosts, dilatations, and the special conformal generator \cite{son-nishida}. In these variables, the second component $\psi_2=i\,\partial_t\psi_1$ is the gradient of the first. The evolution along $x>0$ is generated by the kernel
\begin{align}
\label{eqK}
\mathfrak K(x,t)=\left(\frac{-u}{4\pi\,i\,x}\right)^{1/2}\exp \!\left(-\frac{i\,u\,t^2}{4\,x}\right),
\end{align}
which has the same one-sided $x^{-1/2}$ form as the elements in Eq.~\eqref{eqC2x} at $t=0$. For $n=2$, the NH EP theory is therefore a nonrelativistic CFT in disguise. For $n>2$, the scaling with $\varkappa=1/n$ in $(x,t)$ provides dilatations and translations.

The identification with the Schr\"odinger CFT can be made quantitative. In the notation of Ref.~\cite{son-nishida}, with $x$ as the time and $t$ as the position, the annihilation field $\psi_1$ has particle number $\mathfrak N=-1$ and the mass is $\mathfrak m=-u/2$. Equation~(44) of that reference gives the two-point function of a primary with particle number $\mathfrak N$ as $G\propto x^{-\Delta_{\mathcal O}}\exp\!\left(-i\,\mathfrak N\,\mathfrak m\,t^2/(2\,x)\right)$, where the mass $\mathfrak m$, set to unity there, has been restored. The free field has $\Delta_{\mathcal O}=d/2$ in $d$ space dimensions [cf. Eq.~(27) therein], which equals $1/2$ here. For $\mathfrak N=-1$ and $\mathfrak m=-u/2$, this is the kernel of Eq.~\eqref{eqK} up to a constant. The correlator $\langle\psi_1\,\bar\psi_2\rangle$, whose Fourier transform is the element $\mathsf G_{12}=1/(\omega^2-u\,k)$ of Eq.~\eqref{eqres}, is therefore the Schr\"odinger two-point function of a primary of dimension $1/2$. Its exponent equals $\Delta_1+\bar\Delta_2=1/2$ from Eq.~\eqref{eqz}, as it must. The second component $\psi_2=i\,\partial_t\psi_1$ is a descendant generated by the translation in the NR position, and the staircase step $\varkappa=1/2$ corresponds to one unit of NR dimension. The NR dimensions are measured in units in which the time has dimension $-2$, and the dimensions used here are measured in units in which $x$, the NR time, has dimension $-1$.

Two consequences follow. First, the free theory contains one primary pair, $\psi_1$ and $\bar\psi_2$, and its descendants, and the data are those of a Galilean-invariant free field. Second, the NR theory has no stress tensor of the Virasoro type, and the notion of a central charge is absent. The one-sidedness of the correlators in $x$ is the statement that they are retarded in the NR time. The entanglement entropy, which depends on the real-space structure of the filled state in $x$, is the only quantity that can distinguish the EP from a trivial band, and it is the subject of Sec.~\ref{secee}.

The equation of motion, Eq.~\eqref{eqsingle}, states that the descendant $\left(i\,\partial_x-u^{-1}\,\partial_t^2\right)\psi_1$ vanishes, which is the free-field relation of a primary with $\Delta_{\mathcal O}=d/2$. The descendants are $\partial_t^{p}\,\partial_x^{q}\,\psi_1$ modulo this relation, and the complex mass $-u/2$ does not affect it, since the relation is algebraic. The single-particle levels on the ring are proportional to $\sqrt{j+\varepsilon}$, which is not integer spaced, and there are therefore no Virasoro-type towers.

The Schr\"odinger case $(n,\nu)=(2,1)$ and the GCA case $n=\nu=2$ of Sec.~\ref{secgca} are the members $\mathsf N=1$ and $\mathsf N=2$ of the family of finite-dimensional conformal Galilei algebras with the dynamical exponent $2/\mathsf N$ and integer $\mathsf N>0$ \cite{henkel,duval-horvathy}. With $x$ as the time, the local model has the dynamical exponent $n/\nu=\varkappa^{-1}$, and a member of the family exists only if $2\,\nu/n$ is a positive integer. This holds for $(2,1)$ and for $\nu=n$, and it fails for $\nu=1$ and $n\geq3$, in line with Table~\ref{tabcases}. Whether the free theory realises the algebra for $2\,\nu/n\geq3$, as for $(n,\nu)=(2,3)$, is not examined.

\subsection{Three bands}
\label{secthree}

For $n=3$ and $\nu=1$, the Bloch Hamiltonian is $H_3(k)=\begin{pmatrix}0&1&0\\0&0&1\\u\,k&0&0\end{pmatrix}$, and the branches are $E_s=\varsigma^{s}\,|k|^{1/3}e^{i\vartheta/3}$. Take $0<\phi<\pi/2$. The condition $\Re E_s<0$ gives
\begin{align}
\mathcal S_+=\{1,2\}\,, \quad \mathcal S_-=\{1\}\,.
\end{align}
The number of filled branches therefore changes by one across the EP, which is not possible for $n=2$ (cf. Fig.~\ref{figbranches}). The coefficients in Eq.~\eqref{eqC} are $c_0=2/3$ and $c_m=-1/3$ for $m\neq 0$ on the side $k>0$, and $c_m=\varsigma^{m}/3$ on the side $k<0$. Equation~\eqref{eqdiag} gives, for every diagonal element,
\begin{align}
C_{aa}(x)=\frac12\,\delta(x)+\frac{i}{6\pi\,x}\,.
\end{align}
The corner element has the slowest decay. From Eq.~\eqref{eqCx} with $m=-2$,
\begin{align}
C_{13}(x)=-\frac{i\,\Gamma(1/3)}{6\pi}\,e^{-2i\phi/3}\,\frac{\sgn(x)}{|x|^{1/3}}\,.
\end{align}
It is odd in $x$, and the correlations are therefore not one-sided, in contrast to the two-band case. The other off-diagonal elements decay as $|x|^{-2/3}$, $|x|^{-4/3}$, and $|x|^{-5/3}$, according to $a-b=-1,1,2$. For $\phi>\pi/2$, the roles of the two sides are exchanged and the jump in the filling has the opposite sign. At $\phi=\pi/2$, one branch has a vanishing real part, and the ground state is not fixed by the criterion $\Re E_s<0$. The filling is thus unambiguous only for generic phases, and sets $\mathcal S_\pm$ of different sizes on the two sides are found for all odd $n$.

\subsection{Symmetry-restricted three-band chains}
\label{secsym}

Symmetries restrict which entries of the perturbation can appear. For three bands, P and C symmetry [cf. Eqs.~\eqref{eqPham} and \eqref{eqCham}] confine the perturbation of the Jordan block to the upper-2 Hessenberg form, whereas parity-time (PT) symmetry allows the upper-3 form \cite{ips-puiseux}. In the P-symmetric case, the entries below the diagonal are $k\left(b_{21}\,\lvert 2\rangle\langle 1\rvert+b_{32}\,\lvert 3\rangle\langle 2\rvert\right)$, and the two entries of the Jordan block acquire corrections, $1+\beta_1\,k$ and $1+\beta_2\,k$. The characteristic polynomial is
\begin{align}
\det\left(E-H\right)=E^3-E\,k\left[b_{21}+b_{32}+k\left(\beta_1\,b_{21}+\beta_2\,b_{32}\right)\right],
\end{align}
and the spectrum consists of a flat band $E=0$ and of the pair $E=\pm\sqrt{k\left(b_{21}+b_{32}\right)}$ at leading order. The C-symmetric case has the same cubic structure. Both entries below the diagonal are compatible with the staircase only for $\varkappa=1/2$, in agreement with the $\{2,1\}$ ring structure of Ref.~\cite{ips-puiseux}. The theory therefore contains a square-root sector of the type of Sec.~\ref{sectwo} together with a dispersionless mode that belongs to the same Jordan chain. For this mode, $\Re E=0$ identically, and the criterion $\Re E_s<0$ does not fix its occupation. The vacuum then requires an additional prescription, and we do not pursue it here. On the subset $b_{21}+b_{32}=0$, the square-root term vanishes and the pair becomes $E=\pm\,k\sqrt{b_{21}\left(\beta_1-\beta_2\right)}$. The dispersion is then linear at the same defective point if $b_{21}\neq0$ and $\beta_1\neq\beta_2$. The same criterion holds for C symmetry. The characteristic polynomial has the form $E^3-E\,\Xi(k)$ with $\Xi(k)=\Xi_1\,k+\Xi_2\,k^2+\mathcal O\!\left(k^3\right)$, and the pair is linear if $\Xi_1=0$ and $\Xi_2\neq0$. In the P-symmetric case, $\Xi_1=b_{21}+b_{32}$ and $\Xi_2=\beta_1\,b_{21}+\beta_2\,b_{32}$. In the PT-symmetric case, the corner entry is allowed and fixes $\varkappa=1/3$ as in Sec.~\ref{secthree}. The entries with $\ell=2$ have dimension $5/3$, which exceeds $1+\varkappa=4/3$, and they only correct the cube-root dispersion at higher order.

The conditions for a linear splitting can be stated explicitly for the P- and C-symmetric Bloch Hamiltonians near an EP$_3$, and we write them in the parametrisation of Ref.~\cite{ips-puiseux}. Let $k$ be the deviation of the momentum from the EP. For P symmetry, let $\mathsf b$, $\mathsf c$, $\mathsf d$, $\mathsf g$, and $a_1,\dots,a_4$ be complex numbers with $\mathsf c$, $\mathsf d$, and $\mathsf g$ nonzero, and let $P=\mathrm{diag}\{-1,1,1\}$. The Bloch Hamiltonian is
\begin{align}
\label{eqPham}
H_{\rm P}(k)=\begin{pmatrix}0&\mathsf b&\mathsf c\\ \mathsf d&0&0\\ \mathsf g&0&0\end{pmatrix}+k\begin{pmatrix}0&a_1&a_2\\ a_3&0&0\\ a_4&0&0\end{pmatrix}, \quad P\,H_{\rm P}(k)\,P^{-1}=-\,H_{\rm P}(k)\,.
\end{align}
For $\mathsf b=-\,\mathsf c\,\mathsf g/\mathsf d$, the matrix $H_{\rm P}(0)$ is nilpotent with a single Jordan block of size three, and $k=0$ is therefore an EP$_3$. The eigenvalues of $H_{\rm P}(k)$ are $0$ and $\pm\sqrt{\Xi(k)}$ with $\Xi(k)=\Xi_1\,k+\Xi_2\,k^2$, where
\begin{align}
\label{eqPXi}
\Xi_1=a_1\,\mathsf d+a_2\,\mathsf g+\mathsf c\left(a_4-\frac{a_3\,\mathsf g}{\mathsf d}\right), \quad \Xi_2=a_1\,a_3+a_2\,a_4\,.
\end{align}
In the Jordan basis $\left\{H_{\rm P}(0)^2\,e_2,\,H_{\rm P}(0)\,e_2,\,e_2\right\}$ of $H_{\rm P}(0)$, with $e_2=(0,1,0)^T$, the entries below the diagonal of the first-order term are $b_{21}=a_1\,\mathsf d+a_2\,\mathsf g$ and $b_{32}=\mathsf c\left(a_4-a_3\,\mathsf g/\mathsf d\right)$, and the corrections to the Jordan block are $\beta_1=a_4/\mathsf g$ and $\beta_2=-\,a_1\,\mathsf d/\left(\mathsf c\,\mathsf g\right)$. These values reproduce $\Xi_1=b_{21}+b_{32}$ and $\Xi_2=\beta_1\,b_{21}+\beta_2\,b_{32}$. The coefficient $\Xi_1$ vanishes for $a_4=a_3\,\mathsf g/\mathsf d-\left(a_1\,\mathsf d+a_2\,\mathsf g\right)/\mathsf c$, and then $\Xi_2=\left(a_1\,\mathsf d+a_2\,\mathsf g\right)\left(a_3\,\mathsf c-a_2\,\mathsf d\right)/\left(\mathsf c\,\mathsf d\right)$. The splitting is therefore linear in this direction if and only if $\left(a_1\,\mathsf d+a_2\,\mathsf g\right)\left(a_2\,\mathsf d-a_3\,\mathsf c\right)\neq0$.

For C symmetry, the symbols $\mathsf b$, $\mathsf c$, $\mathsf d$, and $a_1,a_2,a_3$ denote a new set of complex numbers, with $\mathsf b$ and $\mathsf c$ nonzero. The Bloch Hamiltonian is
\begin{align}
\label{eqCham}
H_{\rm C}(k)=\begin{pmatrix}\mathsf d&\mathsf b&0\\ \mathsf c&0&\mathsf b\\ 0&\mathsf c&-\mathsf d\end{pmatrix}+k\begin{pmatrix}a_1&a_2&0\\ a_3&0&a_2\\ 0&a_3&-a_1\end{pmatrix}, \quad 
C=\begin{pmatrix}0&0&1\\ 0&-1&0\\ 1&0&0\end{pmatrix}, \quad
C\,H_{\rm C}(k)^{T}\,C^{-1}=-\,H_{\rm C}(k)\,.
\end{align}
For $\mathsf d=i\sqrt{2\,\mathsf b\,\mathsf c}$, the matrix $H_{\rm C}(0)$ is nilpotent with a single Jordan block of size three, and $k=0$ is an EP$_3$. The eigenvalues of $H_{\rm C}(k)$ are $0$ and $\pm\sqrt{\Xi(k)}$ with $\Xi(k)=\Xi_1\,k+\Xi_2\,k^2$, where
\begin{align}
\label{eqCXi}
\Xi_1=2\,i\sqrt{2\,\mathsf b\,\mathsf c}\;a_1+2\left(a_3\,\mathsf b+a_2\,\mathsf c\right), \quad \Xi_2=a_1^2+2\,a_2\,a_3\,.
\end{align}
The coefficient $\Xi_1$ vanishes for $a_1=i\left(a_3\,\mathsf b+a_2\,\mathsf c\right)/\sqrt{2\,\mathsf b\,\mathsf c}$, and then $\Xi_2=-\left(a_2\,\mathsf c-a_3\,\mathsf b\right)^2/\left(2\,\mathsf b\,\mathsf c\right)$. The splitting is therefore linear in this direction if and only if $a_2\,\mathsf c\neq a_3\,\mathsf b$.

\section{Entanglement entropy and finite-size spectrum}
\label{secprobes}

The central charge can be extracted from the entanglement entropy of a segment and from the finite-size spectrum of a ring, and the two probes are treated in turn.

\subsection{Entanglement entropy}
\label{secee}

For free fermions with a dispersion $E\sim k^{\varkappa}$ and $\varkappa\neq 1$, there is no stress tensor, and the entanglement entropy is the most direct probe of a central charge. For a Hermitian chain, the coefficient of the logarithm is determined by the equal-time correlation matrix alone and is independent of the dispersion. The EP can therefore affect it only through the structure of $C(k)$ at $k=0$. For the biorthogonal state, this structure is unusual, since $C(k)$ is an NH projector with a divergent corner element. We ask which part of the entropy is universal by comparing regularisations that make $C(k)$ bounded.

The entanglement entropy of a segment of $L$ sites is obtained from the restriction $C_A$ of the equal-time correlation matrix to the segment. If $\tilde\nu_m$ denote the $2\,L$ eigenvalues of $C_A$, we define
\begin{align}
\label{eqS}
S=-\sum_{m=1}^{2L}\left[\tilde\nu_m\,\ln\tilde\nu_m+\left(1-\tilde\nu_m\right)\ln \!\left(1-\tilde\nu_m\right)\right]\,,
\end{align}
with the principal branch of the logarithm, as in Refs.~\cite{prb107,yi-2023}.

The symbol $C(k)$ of Eq.~\eqref{eqC2} is unbounded at $k=0$, and we regularise the EP on a lattice. The corner entry of $H_2(k)$ in Eq.~\eqref{eqham} is replaced by $u\,f(k)$, which gives
\begin{align}
\label{eqH2reg}
H_2(k)=\begin{pmatrix}0&1\\u\,f(k)&0\end{pmatrix},
\end{align}
and we consider the two choices
\begin{align}
\label{eqreg}
f_{\rm lat}(k)=\mathcal Z(k)\,, \quad f_{\epsilon}(k)=\frac{\mathcal Z(k)}{\sqrt{\left|\mathcal Z(k)\right|^2+\epsilon^2}}\,, \quad \mathcal Z(k)=1-e^{-i\,k}\,.
\end{align}
Both vanish linearly at $k=0$. The modulus of $f_{\epsilon}$ approaches unity for $|k|\gg\epsilon$, and the band is then unitary away from the EP. The lattice regulator is local, and the corresponding real-space Hamiltonian, in the Fourier convention of the SSH chain above, is
\begin{align}
\label{eqHlat}
\hat H_{\rm lat}=\sum_j\left[\psi_{j,1}^\dagger\,\psi_{j,2}+u\left(\psi_{j,2}^\dagger\,\psi_{j,1}-\psi_{j,2}^\dagger\,\psi_{j+1,1}\right)\right],
\end{align}
with a one-sided hopping. The regulator $f_{\epsilon}$ is defined in momentum space. It is analytic and periodic in $k$ for $\epsilon>0$, and its hopping amplitudes therefore decay exponentially with the distance.

For the lattice regulator and $0<\phi<\pi/2$, the filled branch can be found in closed form. With $\mathcal W=e^{-i\,k}$, one has $\Re\left(1-\mathcal W\right)>0$ for $|\mathcal W|<1$, and the argument of $u\,(1-\mathcal W)$ lies in the interval $(\phi-\pi/2,\phi+\pi/2)\subset(-\pi/2,\pi)$. The principal square root of $u\,(1-\mathcal W)$ is analytic in the open unit disc and has a positive real part, and the same holds on the circle $|\mathcal W|=1$ away from $\mathcal W=1$. The condition $\Re E<0$ thus selects
\begin{align}
\label{eqElat}
E_{\rm o}(k)=-\left[u\left(1-e^{-i\,k}\right)\right]^{1/2}
\end{align}
for all $k\neq 0$. Both $E_{\rm o}$ and $1/E_{\rm o}$ are analytic functions of $\mathcal W$ in the unit disc and contain only non-negative powers of $\mathcal W$. The infinite-chain correlators $C_{12}(x)$ and $C_{21}(x)$ are therefore supported on $x\geq 0$, which is the lattice version of the one-sidedness found in Eq.~\eqref{eqC2x}. The diagonal elements equal $\delta_{x\,0}/2$. The matrix $C_A$ is then block lower-triangular in the site index, and its eigenvalues are those of the diagonal block
\begin{align}
C(x=0)=\frac12\begin{pmatrix}1 & 1/\Eo^{(0)}\\ \Eo^{(0)} & 1\end{pmatrix},
\end{align}
where $\Eo^{(0)}=-e^{i\phi/2}$ is the value of $E_{\rm o}$ at $\mathcal W=0$. This block is a projector of rank one, and all eigenvalues of $C_A$ are therefore zero or unity. The entropy of Eq.~\eqref{eqS} vanishes for every $L$. The transposed convention for the biorthogonal expectation value gives an upper-triangular matrix with the same diagonal blocks and leads to the same conclusion.

\begin{figure}[t!]
\centering
\includegraphics[width= 0.75 \linewidth]{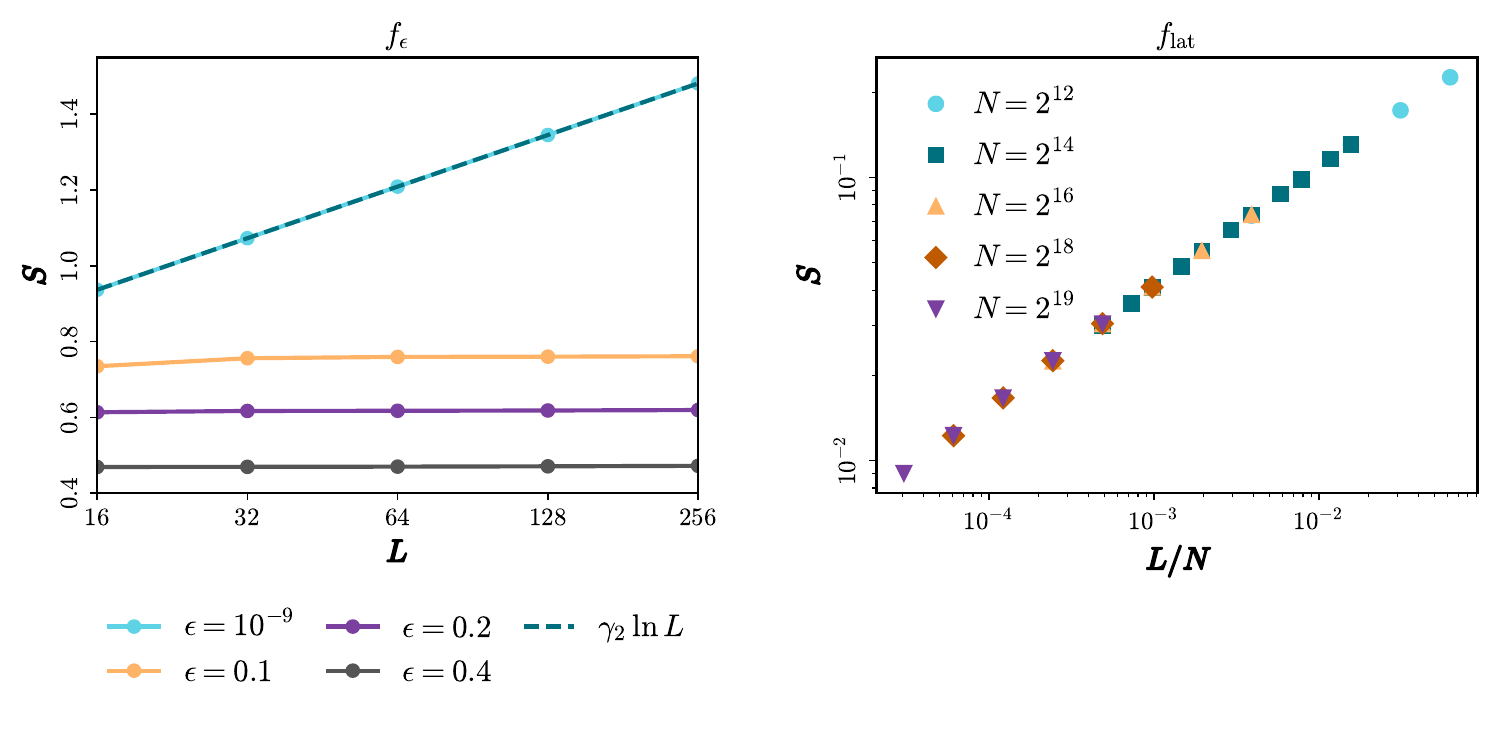}
\caption{\label{figee} Two-band EP chain with $\phi=\pi/4$: entanglement entropy $S$ of a segment of $L$ sites. Left: unimodular regulator $f_\epsilon$, extrapolated to $N\to\infty$ for $\epsilon>0$ and at $N=2^{17}$ for $\epsilon=10^{-9}$, together with a line of slope $\gamma_2$ of Eq.~\eqref{eqgamma2} (dashed). Right: lattice regulator $f_{\rm lat}$ against $L/N$ on rings of $N$ sites.}
\end{figure}

This result holds for the infinite chain. On a ring of $N$ sites, the momenta are $k_j=2\pi\,(j+1/2)/N$, and the wrap-around of the correlators gives a nonzero entropy (cf. Appendix~\ref{appnum}). The right panel of Fig.~\ref{figee} shows that, at fixed $L$, the entropy decreases with $N$, and that the data for different $N$ collapse onto a single function of $L/N$. This is consistent with the exact result and identifies the entropy of the lattice regulator as a finite-size effect.

For $\epsilon\to 0$, one has $|f_{\epsilon}|\to 1$ for all $k\neq 0$. Then $|E_{\rm o}|=1$ and $1/E_{\rm o}=E_{\rm o}^*$, and $C(k)$ is a Hermitian projector, $C(k)=\lvert v\rangle\langle v\rvert$ with $v=\left(1,E_{\rm o}\right)^T/\sqrt{2}$. Writing $E_{\rm o}=e^{i\check\theta}$ and using $\arg \mathcal Z=(\pi-k)/2$ for $0<k<\pi$ and $\arg \mathcal Z=-(\pi+k)/2$ for $-\pi<k<0$, one finds
\begin{align}
\check\theta(k)=\pi+\frac{\phi}{2}+\frac{\pi\,\sgn(k)-k}{4}\,.
\end{align}
The phase $\check\theta$ is continuous for $k\neq 0$, including the zone boundary, and it jumps by $\pi/2$ at $k=0$. The symbol is thus bounded with a single jump discontinuity, which is the setting of the Fisher--Hartwig analysis of block-Toeplitz determinants. The parameter $\phi$ enters $C(k)$ only through the constant similarity transformation $\mathrm{diag}\left(1,e^{i\phi/2}\right)$, and the spectrum of $C_A$ is therefore independent of $\phi$ for $0<\phi<\pi/2$.

The left panel of Fig.~\ref{figee} shows that, for $\epsilon=10^{-9}$, the entropy grows linearly in $\ln L$, and it is independent of $N$ to four digits for rings of $2^{16}$ to $2^{18}$ sites. For $\epsilon>0$, the entropy extrapolated to $N\to\infty$ saturates with $L$ at a value that increases as $\epsilon$ is reduced, and the logarithm of the limit $\epsilon\to 0$ is replaced by saturation. The eigenvalues of $C_A$ are real and lie in the unit interval to round-off accuracy in all the calculations, and the entropy is real. For the biorthogonal state with the filling $\Re E<0$, the EP alone therefore does not produce a logarithm. The entropy vanishes in the infinite chain for the regulator that preserves the analytic structure of the filled branch. A logarithm is found when the regulator makes $C(k)$ Hermitian away from $k=0$, and it is then accompanied by the jump discontinuity of the Hermitian symbol.

The logarithmic coefficient for the unimodular regulator is fixed by the jump of the symbol, and it can be obtained without further numerics. Write $C(0^\mp)=\lvert v_\mp\rangle\langle v_\mp\rvert$ with $v_\mp=\left(1,e^{i\check\theta_\mp}\right)^T/\sqrt{2}$ and $\Theta=\check\theta_+-\check\theta_-=\pi/2$. The overlap of the two filled states is $\mathcal Q=|\langle v_-|v_+\rangle|^2=\cos^2\!\left(\Theta/2\right)=1/2$. Appendix~\ref{appfh} shows, on the basis of the matrix Fisher--Hartwig asymptotics stated there, that the coefficient of $\ln L$ in the entropy is determined by the eigenvalues of $M(\lambda)=\left [\lambda-C(0^-)\right ]^{-1} \left[\lambda-C(0^+)\right ]$, and that for a pair of rank-one projectors it takes the form
\begin{align}
\label{eqgamma2}
S=\gamma_2\,\ln L+\mathcal O\!\left(L^0\right), \quad \gamma_2=\frac{\mathfrak{c}(\varrho)}{3}\,, \quad \varrho=\sin \!\left( \Theta/2 \right),
\end{align}
where the function $\mathfrak{c}$ is
\begin{align}
\label{eqceff}
\mathfrak{c}(\varrho)=-\frac{6}{\pi^2}\Big\{\left[\left(1+\varrho\right)\ln\!\left(1+\varrho\right)+\left(1-\varrho\right)\ln\!\left(1-\varrho\right)\right]\ln\varrho+\left(1+\varrho\right)\mathrm{Li}_2\!\left(-\varrho\right)+\left(1-\varrho\right)\mathrm{Li}_2\!\left(\varrho\right)\Big\}\,.
\end{align}
This is the effective central charge of a free-fermion chain with a conformal interface of transmission amplitude $\varrho$~\cite{eisler-peschel}, and it satisfies $\mathfrak{c}(1)=1$ and $\mathfrak{c}(0)=0$. For $\Theta=\pi/2$, one has $\varrho=1/\sqrt{2}$ and $\mathfrak{c}\left(1/\sqrt{2}\right)=0.5896$, and hence $\gamma_2=0.19655$. The slope of the numerical entropy for $\epsilon=10^{-9}$ agrees with $\gamma_2$ to within $10^{-4}$ (cf. the dashed line in Fig.~\ref{figee}). The jump angle is fixed by the Puiseux exponent. The phase of $f_\epsilon$ jumps by $\pi$ across $k=0$, because $\mathcal Z(k)\simeq i\,k$, and the square root halves this jump. The same value $\Theta=\pi/2$ thus holds for every regulator that preserves $|E_{\rm o}|=1$ away from the EP. For $\epsilon>0$, the logarithm is cut off at $L\sim 1/\epsilon$, and the plateaus in Fig.~\ref{figee} rise per halving of $\epsilon$ by an amount close to $\gamma_2\ln 2$.

The resonant case provides the calibration of the entropy. For $n=\nu=2$, we use the regulator $f_{\rm res}(k)=4\sin^2 \!\left( \frac{k}{2} \right)$ in place of $k^2$ in Eq.~\eqref{eqH2reg}. In real space, this is
\begin{align}
\label{eqHres}
\hat H_{\rm res}=\sum_j\left[\psi_{j,1}^\dagger\,\psi_{j,2}+u\left(2\,\psi_{j,2}^\dagger\,\psi_{j,1}-\psi_{j,2}^\dagger\,\psi_{j+1,1}-\psi_{j,2}^\dagger\,\psi_{j-1,1}\right)\right].
\end{align}
The regulator gives $E_{\rm o}(k)=-e^{i\phi/2}\,2\,\left|\sin \!\left( \frac{k}{2} \right)\right|$ and the symbol of Eq.~\eqref{eqlin}, with $1/|k|$ replaced by $1/\left(2\,\left|\sin \!\left( \frac{k}{2} \right)\right|\right)$. The eigenvalues of $C_A$ now leave the unit interval and come in pairs $\tilde\nu_m$ and $1-\tilde\nu_m$. As in Refs.~\cite{prb107,yi-2023}, only the real part of the entropy is meaningful, since the imaginary part depends on the branch of the logarithm. The real part is negative and decreases with $L$. Table~\ref{tabeeres} shows the local slopes $\partial S/\partial\ln L$ between successive segment lengths for rings of increasing size. At fixed $L$, the slopes move towards more negative values as $N$ grows, and the extrapolation of the first column in $1/\ln N$ is compatible with the value $c/3=-2/3$ of the SF theory. The convergence is slow, and the extrapolated value depends on the empirical form of the fit. The value $c_{\rm eff}=1$ that Ref.~\cite{yi-2023} associates with antiperiodic boundary conditions is not found for this regulator, and the half-integer grid with $N\gg L$ behaves like the periodic case with an infinitesimal shift. On small rings with $L$ up to $N/2$, a fit of $\Re S$ to the logarithm of the chord length $(N/\pi)\sin(\pi L/N)$ gives a slope of less than half the magnitude of $c/3$. This slope is stable under changes of $N$ and of the fitting window, and we have not resolved this discrepancy. The relation to the boundary conditions of Ref.~\cite{yi-2023} remains open.

\begin{table}[t!]
\centering
\small
\renewcommand{\arraystretch}{1.5}
\begin{tabular}{|c|c|c|c|}
\hline
$N$ & $L=16\to 32$ & $L=32\to 64$ & $L=64\to 128$ \\
\hline
$2^{14}$ & $-0.526$ & $-0.511$ & $-0.491$ \\
\hline
$2^{16}$ & $-0.549$ & $-0.538$ & $-0.526$ \\
\hline
$2^{18}$ & $-0.566$ & $-0.558$ & $-0.549$ \\
\hline
$2^{20}$ & $-0.578$ & $-0.572$ & $-0.565$ \\
\hline
\end{tabular}
\caption{\label{tabeeres} Two-band EP chain with the resonant regulator $f_{\rm res}$ and $\phi=\pi/4$: slope $\partial S/\partial\ln L$ of the real part of the entropy between successive segment lengths on a ring of $N$ sites.}
\end{table}

Three statements about the CFT content follow. First, the EP of the analytic lattice regulator carries no entropic central charge, which is consistent with the Schr\"odinger structure found above, in which the correlators are purely retarded in $x$. Second, a regulator that makes the band unitary away from the EP produces a logarithm with a real coefficient, which is neither the Dirac value $1/3$ nor the value $-2/3$ of the ghost theory. Its value depends on the EP only through the angle $\Theta$ between the filled states on the two sides, and not through $\mathcal Z$. Third, none of the regularisations of the square-root EP considered here gives a complex central charge. The eigenvalues of $C_A$ are real and lie in $[0,1]$, and the complex values reported in Ref.~\cite{yi-2023} are therefore not reproduced by a bounded symbol.

The case $n\geq 3$ with $\nu=1$ differs from $n=2$ in that the number of filled branches can change across the EP (cf. Sec.~\ref{secthree}). This jump in the total filling suggests a logarithmic growth of the entropy, and its coefficient can be isolated with the method used for $n=2$. The unregulated symbol is unbounded because of the corner element, and we therefore consider the unimodular jump model. It is defined by the Bloch Hamiltonian
\begin{align}
\label{eqjump}
H_n^{\rm J}(k)=J_n+i\,u\,\sgn(k)\,\lvert n\rangle\langle 1\rvert\,,
\end{align}
whose eigenvalues are $E_s=\varsigma^{s}\left(i\,u\,\sgn(k)\right)^{1/n}$. Then $|E_s|=1$ and the projectors $P_s$ of Eq.~\eqref{eqproj} are Hermitian, and the symbol $C(k)$ is piecewise constant with the values $C_\pm$ for $\pm k>0$. This is the limit of the unimodular regulator at $\epsilon\to 0$, in which the smooth variation of the phase away from the EP is dropped, and it reproduces the jump $\Theta=\pi/2$ of the case $n=2$. In terms of the continuum phase of Eq.~\eqref{eqeig}, $E^n=u_{\rm c}\,k$ with $u_{\rm c}=i\,u$, the values of $\phi$ that we have tested correspond to $\pi/2<\phi_{\rm c}<\pi$. On a ring, this symbol has a second jump at $k=\pi$ of the same size, and the slope of the entropy of a segment carries a factor of two. We quote the coefficient per jump.

Let $r_\pm$ be the ranks of $C_\pm$. The principal angles between the two filled subspaces are given by the $\min(r_+,r_-)$ largest eigenvalues $\mathcal Q_i$ of $C_+C_-C_+$ on the range of $C_+$. Appendix~\ref{appfh} gives the coefficient of $\ln L$ per jump,
\begin{align}
\label{eqgamman}
\gamma_n=\frac{|r_+-r_-|}{6}+\frac{1}{3}\sum_{i=1}^{\min(r_+,\,r_-)}\mathfrak{c}\!\left(\varrho_i\right), \quad \varrho_i=\sqrt{1-\mathcal Q_i}\,,
\end{align}
in which every unmatched dimension contributes the Fermi-point value $1/6$, and every principal angle contributes the interface function of Eq.~\eqref{eqceff}. Table~\ref{tabgamma} compares this expression with the direct evaluation of the entropy of a segment on a ring of $2^{15}$ sites, from the slopes between $L=32$ and $L=64$ divided by $\ln 2$ and by the number of jumps. The entry for $n=6$ is the prediction of Eq.~\eqref{eqgamman} alone. The agreement is within $10^{-4}$ for $n=2,\dots,5$, and the coefficient does not depend on the phase $\phi$ in the range that we have tested. For $n=3$, the nonzero overlap is $\mathcal Q=8/9$ for every tested $\phi$. This gives $\varrho=1/3$ and $\gamma_3=1/6+\mathfrak{c}(1/3)/3=0.2259$.

\begin{table}[t!]
\centering
\small
\renewcommand{\arraystretch}{1.5}
\begin{tabular}{|c|c|c|c|c|c|}
\hline
$n$ & $r_+$ & $r_-$ & $\gamma_n$ from Eq.~\eqref{eqgamman} & $\gamma_n$ from the entropy & $3\,\gamma_n$ \\
\hline
$2$ & $1$ & $1$ & $0.19655$ & $0.19655$ & $0.5896$ \\
\hline
$3$ & $1$ & $2$ & $0.22591$ & $0.22592$ & $0.6777$ \\
\hline
$4$ & $2$ & $2$ & $0.24690$ & $0.24691$ & $0.7407$ \\
\hline
$5$ & $3$ & $2$ & $0.26415$ & $0.26416$ & $0.7924$ \\
\hline
$6$ & $3$ & $3$ & $0.27806$ & $-$ & $0.8342$ \\
\hline
\end{tabular}
\caption{\label{tabgamma} Unimodular jump model of Eq.~\eqref{eqjump} with $\phi=0.6$: coefficient $\gamma_n$ of $\ln L$ per jump of the symbol.}
\end{table}

The coefficient $3\,\gamma_n$ grows monotonically with $n$ in Table~\ref{tabgamma}. It is not a central charge in the Virasoro sense, since no Virasoro algebra exists for $\varkappa\neq 1$. It is instead an invariant of the way the filled subspace rotates across the EP. Two cautions apply. The unregulated symbol is unbounded, and Eq.~\eqref{eqgamman} does not apply to it. For $n\geq 3$, regularisations with a smooth phase, such as that of Eq.~\eqref{eqreg}, generally add further Fermi points. The condition $\Re E_s=0$ is then met at a finite momentum for one of the bands, and the corresponding jumps contribute separately to the entropy.

For the resonant family $n=\nu\geq 3$ of Sec.~\ref{secresfam}, an entropic coefficient is not available. The symbol of Eq.~\eqref{eqCres} is unbounded at $k=0$ as $|k|^{-(n-1)}$. For $n=4$ with the regulator of Eq.~\eqref{eqH4lat}, the eigenvalues of $C_A$ become very large on rings of $2^{12}$ to $2^{16}$ sites, and the slopes of $\Re S$ against $\ln L$ do not converge with $N$. We therefore report no logarithmic coefficient for $n\geq 3$, and $n=2$ remains the only resonant case in which the lattice entropy is stable enough for a comparison with $c=-2$.

\subsection{Finite-size spectrum and Casimir amplitude}
\label{secfss}

For $\varkappa\neq 1$, there is no stress tensor whose modes could be normalised. The dilatation Ward identity gives only $\varkappa\,T^{t}{}_{t}+T^{x}{}_{x}=0$, and it fixes no central charge. The finite-size spectrum is nevertheless accessible for the free theory, since the ground-state energy of the biorthogonal state is the sum of the filled single-particle energies on the allowed momenta. We consider a ring of length $L$ with the momenta $k_j=2\pi\,(j+\varepsilon)/L$ for $j\in\mathbb{Z}$, where $\varepsilon=0$ is the periodic grid and $\varepsilon=1/2$ the antiperiodic one. A sum $\sum_{j\geq 0}\left[2\pi\,(j+\varepsilon)/L\right]^{\beta}$ is regularised by the Hurwitz zeta function and equals $(2\pi/L)^{\beta}\,\zeta(-\beta,\varepsilon)$. The part of the energy that is extensive in $L$ is nonuniversal and is discarded, and what remains is the Casimir energy $E_0(L)$.

\subsubsection{Resonant case}
\label{subsecfsres}

For $n=\nu=2$, the filled branch is $\Eo=-v\,|k|$ with $v=e^{i\phi/2}$. Using $\zeta(-1,\varepsilon)=-B_2(\varepsilon)/2$ and $B_2(1-\varepsilon)=B_2(\varepsilon)$, with the Bernoulli polynomial $B_2(\varepsilon)=\varepsilon^2-\varepsilon+1/6$, one finds
\begin{align}
\label{eqE0res}
E_0(\varepsilon)=-v\,\frac{2\pi}{L}\left[\zeta(-1,\varepsilon)+\zeta(-1,1-\varepsilon)\right]=v\,\frac{2\pi}{L}\,B_2(\varepsilon)\,.
\end{align}
Writing $E_0=-\pi\,c_{\rm eff}\,v/(6\,L)$, the effective central charge for the twist $\varepsilon$ is
\begin{align}
\label{eqceffa}
c_{\rm eff}(\varepsilon)=-12\,B_2(\varepsilon)=-2+12\,\varepsilon\,(1-\varepsilon)\,.
\end{align}
This gives $c_{\rm eff}=-2$ for the periodic grid and $c_{\rm eff}=1$ for the antiperiodic grid. With $c=-2$, the lowest dimension in the twisted sector is $\Delta_{\min}(\varepsilon)=(c-c_{\rm eff})/24=-\varepsilon\,(1-\varepsilon)/2$, which equals $-1/8$ at $\varepsilon=1/2$. These results reproduce the statements of Sec.~\ref{secghost} directly from the dispersion. The ratio $\zeta(-1)/\zeta(-1,1/2)=-2$ is the whole origin of the difference between the two values. The zero mode at $k=0$, which carries the Jordan block, contributes no energy, and the periodic case differs from the antiperiodic one only through the grid. We have tested Eq.~\eqref{eqceffa} on the lattice with the resonant regulator $f_{\rm res}$, for which $\Eo=-2\,v\,\left|\sin \!\left( \frac{k}{2} \right)\right|$. After the term $-4\,v\,N/\pi$ that is extensive in the number $N$ of sites is subtracted, the remainder agrees with $-\pi\,c_{\rm eff}\,v/(6\,N)$ for $N=2000$ at the twists $\varepsilon=0$, $1/4$, and $1/2$.

The same method applies to $n=\nu$ with $n\geq 3$. The dispersions are $E_s=v_s\,k$ with the complex velocities $v_s=\varsigma^{s}\,u^{1/n}$. The branch $s$ is filled for $k>0$ if $\Re v_s<0$, and for $k<0$ if $\Re v_s>0$. For the antiperiodic grid, the Casimir energy is
\begin{align}
\label{eqE0n}
E_0=-\frac{\pi}{12\,L}\sum_{s=0}^{n-1}\sgn\!\left(\Re v_s\right)v_s\,,
\end{align}
and the periodic value is $-2$ times this. For $n=2$, Eq.~\eqref{eqE0n} gives $c_{\rm eff}=1$. The theory consists of $n$ chiral complex fermions with complex velocities. For odd $n$, the numbers of velocities with positive and with negative real part differ by one, and the right-moving and left-moving sectors are unbalanced. A single velocity and a single $c_{\rm eff}$ cannot then be extracted from Eq.~\eqref{eqE0n}, and the content is instead stated as numbers of right-moving and left-moving species in Sec.~\ref{secresfam}.

\subsubsection{Puiseux case}
\label{subsecfspui}

For $\nu=1$, the filled branches are $E_s=\varsigma^{s}\,|k|^{1/n}\,e^{i\vartheta/n}$, and the filled sets $\mathcal S_\pm$ are those of Sec.~\ref{secgs}. For the antiperiodic grid, each side of $k=0$ contributes the sum $\sum_{j\geq 0}\left[2\pi\,(j+1/2)/L\right]^{1/n}=(2\pi/L)^{1/n}\,\zeta(-1/n,1/2)$, and the two sides carry the phases $e^{i\phi/n}$ and $e^{i(\phi+\pi)/n}$. The Casimir energy is therefore
\begin{align}
\label{eqE0puis}
E_0(L)=\left(\frac{2\pi}{L}\right)^{1/n}\zeta\!\left(-\frac1n,\frac12\right)e^{i\phi/n}\left[\sum_{s\in\mathcal S_+}\varsigma^{s}+e^{i\pi/n}\sum_{s\in\mathcal S_-}\varsigma^{s}\right].
\end{align}
The scaling is $L^{-\varkappa}$ with $\varkappa=1/n$, as it must be. The periodic grid is obtained by replacing $\zeta(-1/n,1/2)$ with $\zeta(-1/n)$, since the mode at $k=0$ has zero energy.

For $n=3$ and the sets $\mathcal S_+=\{1,2\}$ and $\mathcal S_-=\{1\}$ of Sec.~\ref{secthree}, one has $\varsigma+\varsigma^2=-1$ and $e^{i\pi/3}\,\varsigma=-1$. The bracket in Eq.~\eqref{eqE0puis} equals exactly $-2$, and
\begin{align}
E_0(L)=-2\left(\frac{2\pi}{L}\right)^{1/3}\zeta\!\left(-\frac13,\frac12\right)e^{i\phi/3}\,,
\end{align}
which is independent of $\phi$ apart from the phase. For $n=2$, the sets are $\mathcal S_+=\{1\}$ and $\mathcal S_-=\{0\}$, and the bracket equals $-1+i$. We have tested this value on the lattice with the analytic regulator of Eq.~\eqref{eqElat}, which has the phase $\phi_{\rm c}=\phi+\pi/2$ in the continuum notation of Eq.~\eqref{eqeig}. For $\phi=\pi/4$, the coefficient of $L^{-1/2}$ in the energy, after the extensive term is removed, agrees with Eq.~\eqref{eqE0puis}.

For $n=3$, the analytic regulator has a second feature that has to be handled. On the side $k<0$, one of the branches crosses $\Re E_s=0$ at the finite momentum $k_*=2\phi$, because $\arg\left(u\,\mathcal Z\right)$ passes through $-\pi/2$ there. The filled set changes at $k_*$, and the sum over the grid acquires a term of order one that depends on the position of $k_*$ relative to the grid and would mask the $L^{-1/3}$ term. We remove this dependence by choosing $\phi=-\pi/7$, for which $k_*=-2\pi/7$, and by taking $N$ to be a multiple of $7$. The position of $k_*$ in the grid is then the same for all $N$, and the term is absorbed in a constant. With $\varepsilon=1/2$ and $N=7\cdot 2^{m}$ for $m=8,\dots,14$, we fit the ground-state energy to $e\,N+C_0+A\,N^{-1/3}+B\,N^{-2/3}+D\,N^{-1}$. The fitted coefficient $A$ agrees with the prediction of Eq.~\eqref{eqE0puis} for $\phi_{\rm c}=\phi+\pi/2$. The test fixes the filled sets $\mathcal S_+=\{1,2\}$ and $\mathcal S_-=\{1\}$, the phase $e^{i\phi_{\rm c}/3}$, and the cancellation that makes the bracket equal to $-2$.

The amplitude in Eq.~\eqref{eqE0puis} is universal, since it is fixed by the exponent $1/n$ and by the filled sets, and it is complex in general. It is not a central charge, but it is the natural replacement of $c$ for $\varkappa\neq 1$.

\section{Relation to fractional long-range lattice models}
\label{seclr}

A scalar band with $E\sim k^{1/n}$ is realised without any Jordan structure by a lattice with power-law hopping. Comparing it with the local multiband model identifies which CFT data are carried by the non-analytic dispersion alone, and which by the eigenvector singularity. In Ref.~\cite{laskin-zaslavsky}, a chain with the power-law hopping $V_j=V_0/|j|^{\sigma}$ is shown to lead, in the long-wave limit, to a symbol $\propto|k|^{\sigma-1}$ and, hence, to a Riesz fractional derivative for $2\leq\sigma<3$. The single-particle Hamiltonian of this chain is $\hat H_{\rm sym}=-\sum_i\sum_{j\neq 0}V_j\,c_{i+j}^\dagger\,c_i$, with the symbol $h_{\rm sym}(k)=-2\,V_0\sum_{j\geq 1}\cos (k\,j)/j^{\sigma}$. The derivation rests on the expansion of the polylogarithm,
\begin{align}
\label{eqpolylog}
\mathrm{Li}_\sigma\!\left(e^{-\mu}\right)=\Gamma(1-\sigma)\,\mu^{\sigma-1}+\sum_{l=0}^{\infty}\frac{\zeta(\sigma-l)}{l!}\,(-\mu)^l\,,
\end{align}
which is valid for non-integer $\sigma$. The non-analytic term remains the leading one for $1<\sigma<2$, and it is then a fractional power $\alpha=\sigma-1<1$. Choosing $\alpha=1/n$ corresponds to $\sigma=1+1/n$. This is the range relevant for a Puiseux branch point, and it lies below the range $2\leq\sigma<3$~\cite{laskin-zaslavsky}.

The EP model has a chiral feature that the symmetric chain lacks. Since $\Eo\propto(k-i0)^{1/n}$ is not even in $k$ and has a complex coefficient, its real-space kernel is one-sided. A lattice with the one-sided hopping $\hat H_{\rm os}=-V_0\sum_i\sum_{j\geq 1}j^{-\sigma}\,c_i^\dagger\,c_{i+j}$ reproduces the non-analytic part of the filled branch. Its symbol is
\begin{align}
\label{eqlr}
h(k)=-V_0\sum_{j=1}^{\infty}\frac{e^{-i\,k\,j}}{j^{\sigma}}=-V_0\,\mathrm{Li}_\sigma\!\left(e^{-i\,k}\right).
\end{align}
From Eq.~\eqref{eqpolylog} with $\mu=i\,k$ and $\alpha=\sigma-1$,
\begin{align}
\label{eqhk}
h(k)=-V_0\,\zeta(\sigma)+V_0\left|\Gamma(-\alpha)\right|e^{i\pi\alpha/2}\,(k-i0)^{\alpha}+i\,V_0\,\zeta(\alpha)\,k+\mathcal O\!\left(k^2\right).
\end{align}
For $n=2$, one has $\alpha=1/2$ and $\left|\Gamma(-1/2)\right|=2\sqrt{\pi}$. The non-analytic term has the same functional form as $\Eo$ in Eq.~\eqref{eqEo}, up to a constant complex factor. Its Fourier transform [cf. Eq.~\eqref{eqftana}] is supported on one side, which corresponds to a left-sided Liouville fractional derivative of order $\alpha$ instead of the Riesz combination of two-sided derivatives used in the symmetric chain. At large distances, the propagator $g_j(t)=\int\frac{dk}{2\pi}\,e^{i\,k\,j-i\,h(k)\,t}$ is
\begin{align}
g_j(t)\simeq \frac{i\,V_0\,t}{j^{\sigma}}\,\theta(j)\,,
\end{align}
which is the first-order term in the hopping and has a power-law tail on one side only. In imaginary time, the same expression defines a random walk. Since $\exp\left(-\tau\,h(k)\right)$ evaluated at $k=-i\,p$ is $\exp\left(-\tau\,V_0\left|\Gamma(-\alpha)\right|p^{\alpha}\right)$ up to a drift, the scaling limit of the transition probability is a totally skewed L\'evy stable law of index $\alpha=1/n$ supported on $x>0$. This is to be contrasted with the symmetric stable law of Ref.~\cite{laskin-zaslavsky}.

Two differences between the lattice model and the EP model are essential. First, the scalar band of Eq.~\eqref{eqlr} has no eigenvector singularity, and its Petermann factor therefore equals unity and its biorthogonal correlation matrix does not contain the divergent corner element. Second, it is a single-band model, and the Jordan chain and the staircase of dimensions are absent. The lattice model thus captures the nonlocality, the one-sidedness, and the L\'evy structure of the filled branch, while the local multiband model also carries the Jordan structure and the staircase of dimensions.

\section{Discussion and outlook}
\label{secsum}

We have asked whether an EP$_n$ with a Puiseux dispersion admits a conformal description, and the answer depends on which piece of CFT data is meant. The fractional power is the single-band remnant of a local multiband field theory with a Jordan block, and for this theory the symmetry, the dimensions, the correlators, the entropy, and the ring energy can be obtained exactly. The dynamical exponent is $\varkappa=\nu/n$, the fields carry a staircase of dimensions with a uniform step $\varkappa$, and logarithms occur only if $\gcd(n,\nu)>1$. This separates two classes. The resonant class $\nu=n$ is relativistic-like and logarithmic. For $n=2$, it is the SF theory with a complex velocity, and for $n\geq 3$, it consists of right-moving and left-moving chiral complex fermions with a chiral imbalance that vanishes for even $n$. Its correlators contain at most one power of the logarithm, and the twist dependence of the ring energy reproduces the effective central charges of the ghost theory. The Puiseux class $\nu=1$ is non-resonant and has no Virasoro algebra. For $n=2$, it is a free Schr\"odinger theory with $x$ as the time, whose correlators are retarded, and for $n\geq 3$, scale invariance is the only manifest symmetry. In this class, the substitute for the central charge is the universal complex amplitude of the Casimir energy of Eq.~\eqref{eqE0puis}, and the entropy is sensitive to the regularisation. It vanishes for the analytic lattice regulator for $n=2$, and it grows logarithmically with a coefficient fixed by the angle between the filled subspaces for a regulator that makes the band unitary away from the EP [Eq.~\eqref{eqgamman}].

To our knowledge, the following results are new: the derivation of the fractional power from a local model, the resonance criterion for logarithms, the identification of the Schr\"odinger symmetry and of the retarded structure of the $n=2$ correlators, the exact correlators and the chiral decomposition for the resonant family, the entropy coefficient of a jump in terms of principal angles, the Casimir amplitudes for both classes, the tree-level classification of interactions from the staircase of dimensions, and the realisation of the sector of the GCA with vanishing rapidity by the resonant chains. The linear case is the one treated in Refs.~\cite{chang,prb107,io-2026}, where the Virasoro algebra, the staggered modules, and the lattice realisation are established. Here it appears as the resonant member of a family, with the resonance criterion that separates it from the Puiseux class. A lattice with one-sided power-law hopping gives the same non-analytic branch and a fractional derivative of Liouville type, but it has no Petermann divergence and no Jordan structure. This locates the logarithms and the staircase of dimensions in the eigenvector singularity, whereas the one-sidedness of the correlations is a property of the non-analytic branch itself.

The staircase argument fixes the anisotropy in the simplest examples in two spatial dimensions (2d) of Ref.~\cite{ips-emil} as well. For a PT-symmetric three-band model, the characteristic polynomial is $E^3+3\,p\,E-2\,q=0$. Near an EP$_3$, $p$ and $q$ are independent linear combinations of the momentum deviations and serve as local coordinates. The combination $q$ enters through the corner entry and has dimension $1$ with $\varkappa=1/3$, whereas $p$ enters through the subdiagonal entry and has dimension $2/3$. The dispersion is then proportional to the cube root of the deviation in a generic direction and to the square root along the curve $q=0$. These are the weights of the cusp $p^3+q^2=0$ that bounds the lines of EP$_2$s. In the P-symmetric models, the characteristic polynomial is $E^3-g\,E=0$, where $g$ is a linear function of the momentum deviations with complex coefficients near an EP$_3$, and its real and imaginary parts are independent. The dispersion is then isotropic with $\varkappa=1/2$, and the real parts of the three bands coincide on Fermi arcs ending at the EP$_3$s. Across an arc, the principal square root of $g$ jumps, and the filled band changes between the two bands $E=\pm\sqrt{g}$. The projectors of these two bands satisfy $P_+\,P_-=0$, and the overlap that enters Eq.~\eqref{eqgamman} is therefore $\mathcal Q=0$ at every point of the arc. Equation~\eqref{eqceff} gives $\mathfrak{c}(1)=1$, and each crossing of an arc contributes $\gamma=1/3$, independently of the Petermann factor and of the occupation of the flat band. Let $m_x(k_y)$ be the number of crossings of the arcs by the line of fixed $k_y$, let $m_y(k_x)$ be defined in the same way, and let $\langle m_x\rangle=(2\pi)^{-1}\int \mathrm{d}k_y\,m_x(k_y)$ and $\langle m_y\rangle=(2\pi)^{-1}\int \mathrm{d}k_x\,m_y(k_x)$. A Widom-type counting then gives, for a square block of $L\times L$ unit cells,
\begin{align}
\label{eqLlnL}
S=\frac{\langle m_x\rangle+\langle m_y\rangle}{3}\,L\ln L+\cdots,
\end{align}
where the omitted terms include the contributions of the endpoints of the arcs, at which the symbol diverges. These contributions are not controlled by this argument. The entropy of a P-symmetric Lieb lattice, which is described in Appendix~\ref{applieb}, is consistent with Eq.~\eqref{eqLlnL} (cf. Fig.~\ref{figlieb}).

Several limits should be stated. The entropy of the unregulated biorthogonal state for $n\geq 3$ is not determined, since the symbol is unbounded and the Fisher--Hartwig analysis does not apply. The complex central charges reported numerically in Ref.~\cite{yi-2023} are not reproduced by any bounded symbol that we have considered, and their origin remains open. For odd $n$, the unequal numbers of filled branches on the two sides of the EP add a further complication to the notion of a vacuum, which also affects the interaction analysis.

Four directions remain open. The first is the effect of the relevant and marginal interactions, which requires a well-defined vacuum and occupation of the modes for NH systems and goes beyond the tree-level counting of Sec.~\ref{secint}. The second is the comparison with complex CFTs \cite{gorbenko}, whose complex data arise from the collision of fixed points in coupling space \cite{kaplan}. A free quadratic theory has no running coupling, and the relation to our free-field data is therefore indirect and would be tested by adding interactions. The third is the generalisation to more than one spatial dimension, where a generic perturbation of a multifold EP produces direction-dependent exponents \cite{ips-puiseux} and the scaling is anisotropic, with several dynamical exponents. For the P-symmetric Lieb lattice of Appendix~\ref{applieb}, the analogue of the ring energy has not yielded a stable Casimir amplitude in our tests, and a 2d counterpart of Eq.~\eqref{eqE0puis} remains to be found. The fourth is the sector of the GCA with non-zero rapidity and a boost central charge, which the free resonant theories do not contain.

\appendix

\section{Derivations for the Galilean conformal algebra}
\label{appgca}

This Appendix gives the intermediate steps of Sec.~\ref{secgca}, namely the contraction of the chiral algebras, the rescaling of $u$, the correlators at $t\neq0$, and the invariance of $S_0$.

\subsection{Contraction of the chiral algebras}
\label{appgca1}

Let $\mathsf T_\pm=t\mp x/\mathsf v$. The inverse relations are $t=\left(\mathsf T_++\mathsf T_-\right)/2$ and $x=\mathsf v\left(\mathsf T_--\mathsf T_+\right)/2$, which give $\partial_{\mathsf T_\pm}=\frac12\left(\partial_t\mp\mathsf v\,\partial_x\right)$. The fields $\mathcal L^{\pm}_m=-\mathsf T_\pm^{m+1}\,\partial_{\mathsf T_\pm}$ satisfy $\left[\mathcal L^{\sigma}_m,\mathcal L^{\sigma}_n\right]=\left(m-n\right)\mathcal L^{\sigma}_{m+n}$ for $\sigma=\pm$, and $\left[\mathcal L^{+}_m,\mathcal L^{-}_n\right]=0$ since they act on different variables. In the quantum theory, the central terms $\frac{c_\sigma}{12}\,m\left(m^2-1\right)\delta_{m+n,0}$ are added. Equation~\eqref{eqDB} then gives
\begin{align}
\left[\mathcal D_m,\mathcal D_n\right]
=\sum_\sigma\left[\mathcal L^{\sigma}_m,\mathcal L^{\sigma}_n\right], \quad
\left[\mathcal D_m,\mathcal B_n\right] =\frac{1}{\mathsf v}\sum_\sigma\sigma\left[\mathcal L^{\sigma}_m,\mathcal L^{\sigma}_n\right], \quad
\left[\mathcal B_m,\mathcal B_n\right]=\frac{1}{\mathsf v^2}\sum_\sigma\left[\mathcal L^{\sigma}_m,\mathcal L^{\sigma}_n\right],
\end{align}
which is Eq.~\eqref{eqgcaalg} of the main text. Inserting $\partial_{\mathsf T_\pm}$ into Eq.~\eqref{eqDB}, the generators are
\begin{align}
\mathcal D_m=-\mathsf S_m\,\partial_t+\mathsf v^2\,\mathsf A_m\,\partial_x\,, \quad \mathcal B_m=\mathsf S_m\,\partial_x-\mathsf A_m\,\partial_t\,,
\quad \mathsf S_m=\frac12\left(\mathsf T_+^{m+1}+\mathsf T_-^{m+1}\right),\quad
\mathsf A_m=\left(\mathsf T_+^{m+1}-\mathsf T_-^{m+1}\right)/\left(2\,\mathsf v\right).
\end{align}
The binomial expansion $\mathsf T_\pm^{m+1}=t^{m+1}\mp\left(m+1\right)t^{m}\,x/\mathsf v+\mathcal O\!\left(\mathsf v^{-2}\right)$ gives $\mathsf S_m=t^{m+1}+\mathcal O\!\left(\mathsf v^{-2}\right)$ and $\mathsf A_m=-\left(m+1\right)t^{m}\,x/\mathsf v^{2}+\mathcal O\!\left(\mathsf v^{-4}\right)$, and hence Eq.~\eqref{eqDBlim}.

For the Carrollian window, $\mathsf X_\pm=x\mp\mathsf v\,t$ gives $\partial_{\mathsf X_\pm}=\frac12\left(\partial_x\mp\mathsf v^{-1}\,\partial_t\right)$. With $\mathsf S'_m=\frac12\left(\mathsf X_+^{m+1}+\mathsf X_-^{m+1}\right)$ and $\mathsf A'_m=\frac12\left(\mathsf X_+^{m+1}-\mathsf X_-^{m+1}\right)$, one finds
\begin{align}
\mathcal D^{\rm C}_m=-\mathsf S'_m\,\partial_x+\mathsf v^{-1}\,\mathsf A'_m\,\partial_t\,, \quad \mathcal B^{\rm C}_m=-\mathsf v\,\mathsf A'_m\,\partial_x+\mathsf S'_m\,\partial_t\,.
\end{align}
Since $\mathsf S'_m=x^{m+1}+\mathcal O\!\left(\mathsf v^{2}\right)$ and $\mathsf A'_m=-\left(m+1\right)x^{m}\,\mathsf v\,t+\mathcal O\!\left(\mathsf v^{3}\right)$, these reduce to Eq.~\eqref{eqDBC} for $\mathsf v\to0$. The combination $\mathcal B^{\rm C}_m=\mathsf v\left(\mathcal L'^{+}_m-\mathcal L'^{-}_m\right)$ is the $\mathcal B_m$ of Eq.~\eqref{eqDB} with $\mathsf v\to1/\mathsf v$, and the central terms follow from the same substitution.

\subsection{Rescaling of $u$}
\label{appgca4}

Let $\Lambda=\mathrm{diag}\left(1,u^{-1/n},\dots,u^{-(n-1)/n}\right)$. Then $\left(\Lambda\,J_n\,\Lambda^{-1}\right)_{a,a+1}=\Lambda_a/\Lambda_{a+1}=u^{1/n}$, and the corner entry transforms as $\Lambda_n\,u\,k^{\nu}/\Lambda_1=u^{1/n}\,k^{\nu}$. Hence
\begin{align}
\Lambda\,H_n(k;u)\,\Lambda^{-1}=u^{1/n}\,H_n(k;1)\,.
\end{align}
The filled projector of $H_n(k;u)$ is $\Lambda^{-1}\,C(k;1)\,\Lambda$, and the correlation matrix on a block of sites is conjugated by $\mathbb{I}\otimes\Lambda$. For a given filled set, its spectrum, and hence the entropy, does not depend on $u$. The time evolution $e^{-i\,H_n t}$ depends on $u$ only through $u^{1/n}\,t$.

\subsection{Correlators at $t\neq0$}
\label{appgca2}

The filled branch of $H_2(k)$ has $\Eo=-\mathsf v\,|k|$, and $C(k,t)=e^{-i\,\Eo\,t}\,C(k)=e^{i\,\mathsf v\,|k|\,t}\,C(k)$ with $C(k)$ of Eq.~\eqref{eqlin}. Define
\begin{align}
I_1(x,\tilde\alpha)=\int\frac{dk}{2\pi}\,\frac{e^{i\,k\,x+i\,\tilde\alpha\,|k|}}{|k|}\,, \quad I_2(x,\tilde\alpha)=\int\frac{dk}{2\pi}\,|k|\,e^{i\,k\,x+i\,\tilde\alpha\,|k|}\,,
\end{align}
with $\tilde\alpha=\mathsf v\,t$, such that $C_{12}=-I_1/(2\,\mathsf v)$ and $C_{21}=-\mathsf v\,I_2/2$. For $x\neq0$, splitting the integral at $k=0$ gives
\begin{align}
\int\frac{dk}{2\pi}\,e^{i\,k\,x+i\,\tilde\alpha\,|k|}=\frac{1}{2\pi}\left[\frac{i}{x+\tilde\alpha}-\frac{i}{x-\tilde\alpha}\right]=-\frac{i\,\tilde\alpha}{\pi\left(x^2-\tilde\alpha^2\right)}\,.
\end{align}
Then $\partial_{\tilde\alpha} I_1=i\int\frac{dk}{2\pi}\,e^{i\,k\,x+i\,\tilde\alpha\,|k|}=\tilde\alpha/\left[\pi\left(x^2-\tilde\alpha^2\right)\right]$, which integrates to $I_1=-\frac{1}{2\pi}\ln \!\left( \frac{x^2-\tilde\alpha^2}{L_0^2} \right)$, where the $\tilde\alpha$-independent part is fixed by the $t=0$ result of Eq.~\eqref{eqlin}. Similarly, $I_2=-i\,\partial_{\tilde\alpha}\int\frac{dk}{2\pi}\,e^{i\,k\,x+i\,\tilde\alpha\,|k|}=-\left(x^2+\tilde\alpha^2\right)/\left[\pi\left(x^2-\tilde\alpha^2\right)^2\right]$. These give Eq.~\eqref{eqCxt}.

The expansion in $r=\mathsf v^2\,t^2/x^2$ for $|x|\gg|\mathsf v\,t|$ gives $C_{12}=\frac{1}{4\pi\,\mathsf v}\left[\ln \!\left( \frac{x^2}{L_0^2} \right)-r-\dots\right]$ and $C_{21}=\frac{\mathsf v}{2\pi\,x^2}\left(1+3\,r+\dots\right)$. For $|x|\ll|\mathsf v\,t|$, the same expansions hold in $r^{-1}=x^2/\left(\mathsf v^2\,t^2\right)$, with $\ln \!\left( x^2/L_0^2 \right)$ replaced by $\ln \!\left( \mathsf v^2\,t^2/L_0^2 \right)$ up to a constant and the prefactor of $C_{21}$ replaced by $1/\left(2\pi\,\mathsf v\,t^2\right)$. Only even powers of the ratio of $x$ and $\mathsf v\,t$ occur, and the term linear in $\mathsf X/\mathsf T$ of $\exp\left(2\,\mathfrak b\,\mathsf X/\mathsf T\right)$ is absent, which gives $\mathfrak b=0$.

\subsection{Invariance of $S_0$ and the algebra of the realisation}
\label{appgca3}

Let $\check\xi=a\,\partial_x+T\,\partial_t$ with $T=a'\,t+b$, which gives $\partial_x a+\partial_t T=2\,a'$. For $\Phi$ a field with weight $w$, Eq.~\eqref{eqBMS} reads $\delta\Phi=-\left(\check\xi+w\,a'\right)\Phi$. Since $\partial_t T=a'$, one has $\delta\left(\partial_t\psi_a\right)=-\left(\check\xi+\Delta_a\,a'+a'\right)\partial_t\psi_a$. The two terms of $\mathfrak L_0=\bar\psi_a\left[i\,\partial_t\,\delta_{ab}-\left(J_n\right)_{ab}\right]\psi_b$ vary as
\begin{align}
\delta\left(\bar\psi_a\,i\,\partial_t\psi_a\right)
=-\check\xi\left(\bar\psi_a\,i\,\partial_t\psi_a\right)-\left(\bar\Delta_a+\Delta_a+1\right)a'\,\bar\psi_a\,i\,\partial_t\psi_a\,, \quad
\delta\left(\bar\psi_a\,\psi_{a+1}\right)
=-\check\xi\left(\bar\psi_a\,\psi_{a+1}\right)-\left(\bar\Delta_a+\Delta_{a+1}\right)a'\,\bar\psi_a\,\psi_{a+1}\,.
\end{align}
A total derivative $-\partial_x\left(a\,\mathfrak L_0\right)-\partial_t\left(T\,\mathfrak L_0\right)=-\check\xi\,\mathfrak L_0-2\,a'\,\mathfrak L_0$ requires $\bar\Delta_a+\Delta_a=1$ and $\bar\Delta_a+\Delta_{a+1}=2$. The two conditions give $\Delta_{a+1}-\Delta_a=1$. The function $b(x)$ enters only through $T$, and it drops out since $\mathfrak L_0$ has no explicit $t$.

For two transformations $\left(a_1,b_1\right)$ and $\left(a_2,b_2\right)$, the commutator of the vector fields is $\left(a_{12},b_{12}\right)$ with $a_{12}=a_1\,a_2'-a_2\,a_1'$ and $b_{12}=a_1\,b_2'-a_2\,b_1'-a_1'\,b_2+a_2'\,b_1$. The $t$-component of $\left[\check\xi_1,\check\xi_2\right]$ is $a_{12}'\,t+b_{12}$ because $t\left(a_1\,a_2''-a_2\,a_1''\right)=a_{12}'\,t$. The weight terms are constants multiplying $a'$, they commute with $\check\xi$, and their commutator is $\Delta\,a_{12}'$. The transformations therefore close on the same $\left(a_{12},b_{12}\right)$ with the weights included. For $\mathcal D^{\rm C}_m$ with $\left(a,b\right)=\left(x^{m+1},0\right)$ and $\mathcal B^{\rm C}_m$ with $\left(a,b\right)=\left(0,-x^{m+1}\right)$, one finds $\left[\mathcal B^{\rm C}_m,\mathcal B^{\rm C}_n\right]=0$ since $a_1=a_2=0$ gives $a_{12}=b_{12}=0$. The remaining commutators are those of Eq.~\eqref{eqgcaalg} with $\mathsf v\to0$ in the Carrollian form, without central terms at the classical level. The equation of motion from $\delta\bar\psi_a$ is $i\,\partial_t\psi_a=\psi_{a+1}$ for $a<n$, which gives $\partial_t=-i\,J_n$ on the multiplet. Hence $\mathcal B^{\rm C}_{-1}=\partial_t\to-i\,J_n$ and $\mathcal B^{\rm C}_{0}=x\,\partial_t\to-i\,x\,J_n$, and $J_n^{n}=0$ implies $e^{-i\,J_n\,t}=\sum_{j<n}\left(-i\,t\right)^j J_n^{j}/j!$.

\section{Numerical computation of the entropy}
\label{appnum}

This Appendix describes the numerical algorithm for the entropy of Sec.~\ref{secee}. The entropy of Eq.~\eqref{eqS} is computed on a ring of $N$ sites with the momenta $k_j=2\pi\,(j+1/2)/N$ for $j=0,\dots,N-1$, folded into the interval $(-\pi,\pi]$. The half-integer offset corresponds to antiperiodic boundary conditions and excludes the EP from the grid. The smallest distance of a grid point from $k=0$ is $\pi/N$. For every $k_j$, the filled branch $E_{\rm o}(k_j)$ is obtained as the root of $E^2=u\,f(k_j)$ with $\Re E<0$. The calculation stops if $|\Re E_{\rm o}|$ falls below a tolerance at any grid point, since the filling would then be ambiguous. This does not occur for the two regulators of Eq.~\eqref{eqreg} when $0<\phi<\pi/2$.

The correlation matrix between two sites separated by the integer $x$ is
\begin{align}
C_{ab}(x)=\frac1N\sum_{j=0}^{N-1}e^{i\,k_j\,x}\,C_{ab}(k_j)\,,
\end{align}
with $C(k)$ given by Eq.~\eqref{eqC2}. The sum is evaluated explicitly for all $|x|\leq L_{\rm max}-1$, where $L_{\rm max}$ is the largest segment length. A fast Fourier transform is avoided, since the half-integer offset makes the summand antiperiodic under $x\to x+N$, and the periodic wrap-around of the transform would assign a wrong sign to the negative separations. The diagonal elements are $C_{11}(x)=C_{22}(x)=\delta_{x\,0}/2$ for $|x|<N$, because the grid is uniform.

For a segment of $L$ sites, the matrix $C_A$ has the $2\times 2$ block $C(i-j)$ at the position $(i,j)$ for $i,j=1,\dots,L$, where $C(x)$ denotes the matrix with the elements $C_{ab}(x)$. Its $2\,L$ eigenvalues are obtained from a general complex eigensolver, and the entropy is evaluated from Eq.~\eqref{eqS} with the principal branch of the complex logarithm. Eigenvalues within $10^{-14}$ of zero or unity are moved to this distance to avoid the undefined terms $0\ln 0$. The imaginary parts of the eigenvalues remain at the level of round-off error in all the calculations. The same holds for the imaginary part of $S$ whenever the eigenvalues lie in the unit interval, and it is not recorded for the resonant regulator, whose eigenvalues leave this interval.

The construction is validated against a brute-force calculation on a ring of $48$ sites with segments of $6$ sites. The real-space Hamiltonian of the ring is diagonalised, and the filled right and left eigenvectors define the biorthogonal correlation matrix. Its restriction to the first $L$ sites agrees with $C_A$ to round-off accuracy for all three regulators.

The entropy depends on $N$ through the offset $\pi/N$ of the grid from the EP. For $\epsilon>0$, the entropy at fixed $L$ is computed for ring sizes up to $N=2^{19}$. It is fitted for the five largest values of $N$ to $S_\infty+\mathfrak d_1\,N^{-1/2}+\mathfrak d_2\,N^{-1}$, and the extrapolated $S_\infty$ is shown in Fig.~\ref{figee}. The fit form is empirical. For $\epsilon=10^{-9}$, the entropy does not depend on $N$ to the printed accuracy.

The jump model of Sec.~\ref{secee} is treated in the same way, with the grid and the explicit sums of this appendix. The symbol is piecewise constant, $C_{ab}(k)=\left(C_\pm\right)_{ab}$ for $\pm k>0$, and the correlators $C_{ab}(x)=N^{-1}\sum_j e^{i\,k_j\,x}\,C_{ab}(k_j)$ are evaluated for $|x|\leq L-1$. The matrix $C_A$ has dimension $n\,L$, and its eigenvalues are real and lie in $[0,1]$ to round-off accuracy. The slopes quoted in Table~\ref{tabgamma} are obtained from $L=32$ and $L=64$, and they are divided by two to account for the second jump at $k=\pi$.

\section{Logarithmic coefficient of a jump discontinuity}
\label{appfh}

This Appendix derives the logarithmic coefficient of a jump discontinuity that enters Eq.~\eqref{eqgamman} of Sec.~\ref{secee}. Let $C(k)$ be a Hermitian projector symbol with a single jump at $k=0$, taking the values $C_-$ and $C_+$ on the two sides. We take the matrix generalisation of the Fisher--Hartwig asymptotics as an input: for the block-Toeplitz matrix with symbol $\lambda-C(k)$ restricted to a segment of $L$ sites, $\ln\det\left(\lambda-C_A\right)=\dots-\left(\sum_j\eta_j^2\right)\ln L$ at leading logarithmic order, where $e^{2\pi i\,\eta_j}$ are the eigenvalues of $M(\lambda)=\left(\lambda-C_-\right)^{-1}\left(\lambda-C_+\right)$ and the branch of $\eta_j$ is fixed by continuity from $\lambda\to\infty$. For a scalar symbol this is the classical result. We have not proved it for matrix symbols, and the agreement of its consequences with the lattice entropies of Table~\ref{tabgamma} is the check that we rely on. The remainder of the appendix is a derivation from this input.

The density of the eigenvalues of $C_A$ follows from the discontinuity of the logarithmic derivative across the real axis, and the entropy $S=\sum_m h(\tilde\nu_m)$ with $h(\lambda)=-\lambda\ln\lambda-(1-\lambda)\ln(1-\lambda)$ then has the coefficient
\begin{align}
\label{eqfhint}
\gamma=\frac{1}{\pi}\int_0^1 d\lambda\;h(\lambda)\;\Im\,\partial_\lambda\sum_j\eta_j^2\!\left(\lambda+i0\right).
\end{align}
We parametrise $\lambda=1/\left(1+e^{\kappa}\right)$, where $\kappa$ is the entanglement energy, and define $\mathfrak s(\kappa)=\ln\left(1+e^{-|\kappa|}\right)+|\kappa|/\left(1+e^{|\kappa|}\right)=h(\lambda)$, with $\int_{\mathbb R}d\kappa\,\mathfrak s(\kappa)=\pi^2/3$. For a single channel with $C_-=1$ and $C_+=0$, one has $\eta=\left(2\pi i\right)^{-1}\ln\!\left[\lambda/(\lambda-1)\right]=-1/2+i\kappa/(2\pi)$, and Eq.~\eqref{eqfhint} gives $\gamma=1/6$, which is the value of a Fermi point.

For two rank-one projectors $P_\mp=C_\mp$ with overlap $\mathcal Q=\mathrm{tr}\left[P_-P_+\right]$ and $\varrho^2=1-\mathcal Q$, the matrix $M(\lambda)$ has unit determinant and eigenvalues $e^{\pm 2\pi i\,\eta}$. Using $\left(\lambda-P\right)^{-1}=\lambda^{-1}\left(1-P\right)+\left(\lambda-1\right)^{-1}P$, one finds $\mathrm{tr}\,M=2+\left(1-\mathcal Q\right)/\left[\lambda\left(\lambda-1\right)\right]$, which is equivalent to
\begin{align}
\label{eqeta}
\sin^2\!\left(\pi\,\eta\right)=\varrho^2\cosh^2\!\left(\kappa/2\right).
\end{align}
For $|\kappa|<\kappa_c=2\,\mathrm{arccosh}\left(1/\varrho\right)$, $\eta$ is real, and it does not contribute to Eq.~\eqref{eqfhint}, since only the imaginary part of $\sum_j\eta_j^2$ enters. For $|\kappa|>\kappa_c$, $\eta=-1/2+i\,y$ with $\cosh\left(\pi\,y\right)=\varrho\cosh\left(\kappa/2\right)$, and $\sum_j\eta_j^2=2\,\eta^2$ with $\Im\,\eta^2=-y$. Changing the integration variable to $\kappa_0$ with $\cosh\left(\kappa/2\right)=\cosh\left(\kappa_0/2\right)/\varrho$, for which $y=\kappa_0/(2\pi)$, Eq.~\eqref{eqfhint} becomes
\begin{align}
\label{eqgamint}
\gamma(\varrho)=\frac{2}{\pi^2}\int_0^\infty d\kappa_0\;\mathfrak s\!\left(\kappa\left(\kappa_0\right)\right).
\end{align}
For $\varrho=1$, $\kappa=\kappa_0$ and $\gamma=1/3$, which is the value of two opposite Fermi-point jumps. For $\varrho\to 0$, $\gamma\to 0$, since the symbol becomes continuous. For intermediate values, the numerical quadrature of Eq.~\eqref{eqgamint} at $\varrho=1/3$, $1/\sqrt 2$, $0.9$, and $0.99$ agrees with $\mathfrak c(\varrho)/3$ of Eq.~\eqref{eqceff} to machine precision. This closed form is the interface function of Ref.~\cite{eisler-peschel}, and we have not derived it analytically from Eq.~\eqref{eqgamint}.

For projectors of higher rank, Jordan's lemma on the pair of subspaces decomposes the Hilbert space into blocks of dimension one or two, on each of which $C_\mp$ are rank-zero or rank-one projectors. A two-dimensional block spanned by a pair of principal vectors with overlap $\mathcal Q_i$ contributes $\mathfrak c(\varrho_i)/3$ with $\varrho_i^2=1-\mathcal Q_i$. A one-dimensional block on which only one of $C_\mp$ has a filled vector is a single-channel jump and contributes $1/6$, and a block on which both are empty or both are filled contributes nothing. The $\mathcal Q_i$ are the eigenvalues of $C_+C_-C_+$ on the range of $C_+$, and the $\min(r_+,r_-)$ largest of them correspond to the two-dimensional blocks. The number of unmatched dimensions is $|r_+-r_-|$, which gives Eq.~\eqref{eqgamman}.

\section{Entropy of a P-symmetric Lieb lattice}
\label{applieb}

\begin{figure}[t!]
\centering
\includegraphics[width= 0.75 \linewidth]{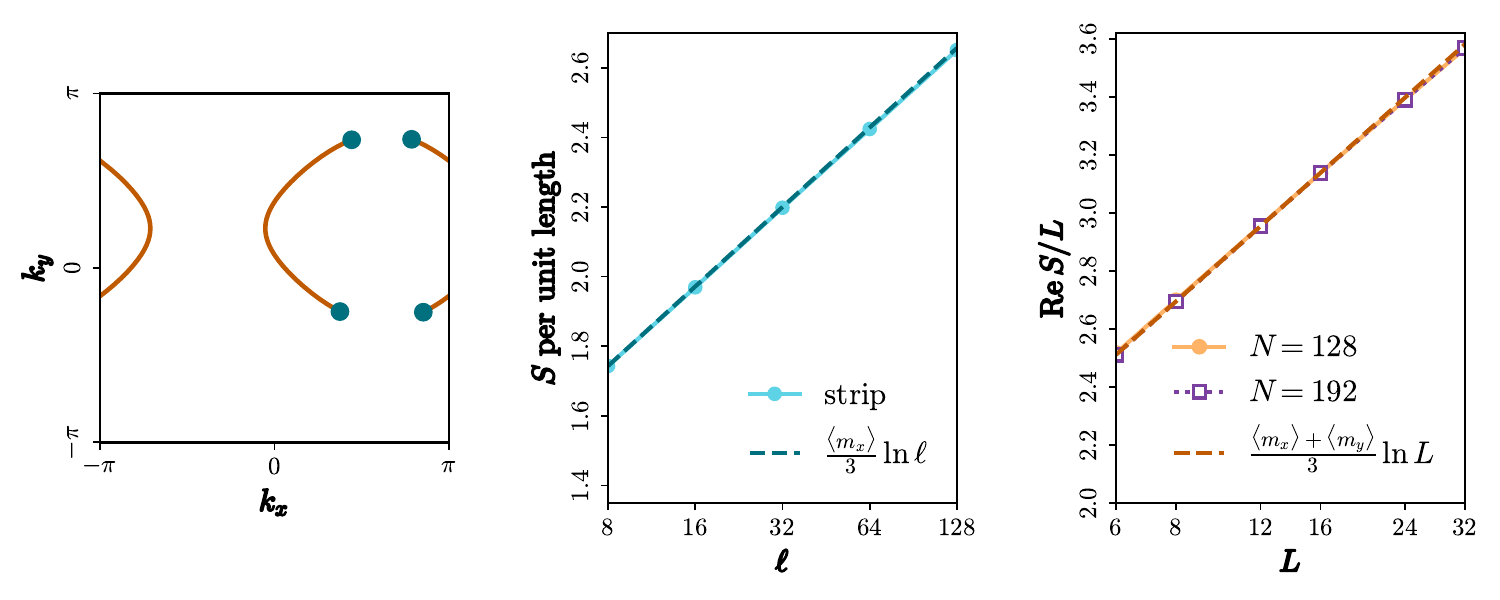}
\caption{\label{figlieb} P-symmetric Lieb lattice: Fermi arcs (lines) and EP$_3$s (dots) in the Brillouin zone (left), strip entropy per unit transverse length with the flat band empty (middle), and real part of the block entropy per unit length on tori of $N\times N$ cells (right). The dashed lines have the slopes of Eq.~\eqref{eqLlnL}.}
\end{figure}

This Appendix treats the P-symmetric Lieb lattice in 2d, which is used to test Eq.~\eqref{eqLlnL} of Sec.~\ref{secsum}. The Lieb lattice has the three orbitals $A$, $B$, and $C$ in each unit cell, and the only hoppings are those of $A$ to $B$ along $x$ and of $A$ to $C$ along $y$. Let $u_0$, $u_1$, $v_0$, $v_1$, $w_0$, $w_1$, $z_0$, and $z_1$ be complex hopping amplitudes. In the gauge in which the orbitals sit at the origin of the unit cell, the Bloch Hamiltonian is
\begin{align}
H(\mathbf{k})=\begin{pmatrix}0&u_0+u_1\,e^{i\,k_x}&w_0+w_1\,e^{i\,k_y}\\ v_0+v_1\,e^{-i\,k_x}&0&0\\ z_0+z_1\,e^{-i\,k_y}&0&0\end{pmatrix}.
\end{align}
This is the P-symmetric form of Sec.~\ref{secsym} with $\Xi(\mathbf{k})=\left(u_0+u_1\,e^{i\,k_x}\right)\left(v_0+v_1\,e^{-i\,k_x}\right)+\left(w_0+w_1\,e^{i\,k_y}\right)\left(z_0+z_1\,e^{-i\,k_y}\right)$, and its eigenvalues are $0$ and $\pm\sqrt{\Xi}$. For generic amplitudes, the zeros of $\Xi$ are isolated EP$_3$s, and the arcs are the curves on which $\Xi$ is real and negative. 
The filled set consists of the band with $\Re E<0$ of the pair, and the flat band is taken as empty or as filled. The correlation matrix of Eq.~\eqref{eqC} is built from the biorthogonal projectors on a momentum grid with half-integer offsets, which excludes the EPs from the grid, and the entropy is evaluated from Eq.~\eqref{eqS} with the real part reported.

Two geometries are used. In the strip geometry, $k_y$ is a good quantum number, and each value of $k_y$ defines a chain of three-orbital sites along $x$. The entropy of a segment of $\ell$ cells is averaged over a uniform grid of $k_y$, which gives the entropy per unit transverse length. The coefficient of $\ln \ell$ is compared with $\langle m_x\rangle/3$ of Eq.~\eqref{eqLlnL}, and the occupation of the flat band does not change the result. In the block geometry, the correlation matrix of an $N\times N$ torus is restricted to a block of $L\times L$ cells, and the $3\,L^2$ eigenvalues of $C_A$ are obtained from a general complex eigensolver. The growth of $S/L$ with $\ln L$ is compared with $\left(\langle m_x\rangle+\langle m_y\rangle\right)/3$ of Eq.~\eqref{eqLlnL}. The real part of $S$ depends only weakly on $N$. In 2d, the eigenvalues of $C_A$ leave the unit interval and acquire imaginary parts, and their excursions grow with $N$. We have not analysed these effects. The overlap $\mathcal Q$ of Eq.~\eqref{eqgamman} has been evaluated at points on the arcs from the projectors at a small distance on either side, together with the Petermann factor of the filled band. The overlap vanishes to round-off accuracy at all the points, whereas the Petermann factor varies strongly along the arcs.

For the hopping amplitudes used in our codes, the arcs and the EP$_3$s are shown in Fig.~\ref{figlieb}, together with the entropies, and the numerical values are as follows.
In the strip geometry, the mean number of crossings is $\langle m_x\rangle=0.988$, and the predicted coefficient of $\ln\ell$ is $\langle m_x\rangle/3=0.329$. The entropy per unit transverse length grows linearly with $\ln\ell$ for $\ell=8,16,\dots,128$, and the coefficients obtained from successive doublings of $\ell$ are $0.326$, $0.330$, $0.326$, and $0.327$. In the block geometry, $\langle m_y\rangle=0.930$, and the predicted coefficient of $L\ln L$ is $\left(\langle m_x\rangle+\langle m_y\rangle\right)/3=0.639$. For $N=192$ and $L=6,8,12,16,24,32$, the local slopes $\mathrm{d}\left(S/L\right)/\mathrm{d}\ln L$ between successive sizes are $0.637$, $0.640$, $0.639$, $0.622$, and $0.622$. The difference $S-0.639\,L\ln L$ is described by $1.35\,L+0.14$ with a root-mean-square residual of $0.05$, while $\mathrm{Re}\,S$ reaches $114$ at $L=32$. A fit with a free coefficient of $L\ln L$ returns values between $0.59$ and $0.61$, depending on the form of the subleading terms. The values of $\mathrm{Re}\,S$ for $N=128$ and $N=192$ differ by $0.05\%$ at $L=32$. The overlap $\mathcal Q$ of the two bands of the pair is below $5\times10^{-12}$ at all of the $296$ points on the arcs and for both occupations of the flat band, apart from the unit eigenvalue of the flat band itself when it is filled. The Petermann factor of the filled band ranges from $1.2$ to $64$ over the same points. At $L=32$, the imaginary part of $S$ is about $-9$ for $N=128$ and about $-10$ for $N=192$, and the largest excursion of an eigenvalue of $C_A$ outside the unit interval is $0.04$ for $N=128$ and $0.25$ for $N=192$.

The interpretation is as follows. The strip results agree with the predicted coefficient, and the block results are consistent with an $L\ln L$ growth and with the predicted coefficient. The slow decrease of the local slope at large $L$ points to subleading terms, which can arise from the corners of the block or from the endpoints of the arcs at the EPs. We cannot separate these contributions over the range of $L$ that is numerically accessible to us.

\bibliography{ref_ep}

\end{document}